\documentclass[11pt]{article}
\usepackage[T1]{fontenc}
\usepackage[utf8]{inputenc}
\usepackage{lmodern}
\usepackage[letterpaper,margin=1in]{geometry}
\usepackage{amsmath}
\usepackage{graphicx}
\usepackage{booktabs}
\usepackage{pdflscape}
\usepackage{afterpage}
\usepackage{needspace}
\usepackage{array}
\usepackage{microtype}
\usepackage[font=small,labelfont=bf]{caption}
\usepackage[hidelinks]{hyperref}
\usepackage{url}
\title{\textbf{Compute buys capacity, not honesty:\\ the time and requirements for raising alignment}}
\author{Janelle Knox-Hayes\\ \small Department of Urban Studies and Planning\\ \small Massachusetts Institute of Technology\\ \small\texttt{jankh@mit.edu}}
\date{\today}
\begin{document}
\maketitle
\begin{abstract}
Training compute is the quantity by which frontier AI systems are now governed, and the quantity by which capability is forecast. Using the MASK honesty benchmark and Epoch AI's compute archive, I construct an effective-capability index fitted to seventeen large language models. I show that capability and alignment part company as models scale. Accuracy, as a measure of capability, rises reliably with compute; the share of responses that are honest, as a measure of alignment, does not move. What shifts is the composition of dishonesty: evasion falls by 25.4 percentage points, lying rises by 26.2, and honesty falls by 0.8 (\textasciitilde{}sampling noise). The index gains 12.4 points against accuracy's 58. Because the benchmark only scores one of at least five axes of honesty, every measured value is at best an upper bound. A flat honesty curve is not convergence but the instrument showing the changing composition of what is counted as honest. Two models at an identical compute figure differ by nine points on the index, three-quarters of what the whole fitted range delivers, so compute does not fix the property. Where regulation exists, compute is the governed axis. Four jurisdictions now set thresholds by training compute, the EU AI Act at $10^{25}$ floating-point operations and California, New York and Illinois at $10^{26}$ integer or floating-point operations, and none requires disclosure of a model's actual compute. Above $10^{26}$ the thirty-two models MASK scored hold one row, a third-party estimate rather than a laboratory disclosure, and no closed-weight developer publishes a post-training figure, so the regulated frontier cannot be fitted at all. What is governed is a magnitude. Where governance is actually needed is in building alignment, which is the direction of a faculty of models, rather than the size of their capability, and it is a facet that cannot be bought with compute.
\end{abstract}
\section{The measurement that is not being made}
This article is about the current state of LLM governance and the implications for how safety and alignment might be better qualified. The existing regulation (across three States and the EU) has targeted training compute as the measure of governance for frontier models. It is the number by which capability is forecast, and it seeks to control capability as a proxy of alignment. There are two challenges. First, nothing requires reporting of compute past the regulated threshold. Second, the regulation specifies the wrong axis. Compute measures capacity, and capacity and honesty do not move together, so a threshold placed on compute governs the factor that does not carry alignment. As a consequence I build an index of effective capability from two public sources, MASK's honesty benchmark and Epoch AI's compute archive, fit it to seventeen models. The instrument shows that accuracy rises while honesty does not across the models. The instrument also shows that what governance really needs is a measurement and control on alignment (which is treated as a product of both honesty and accuracy: discernment). I show that this requires not a measure to control the magnitude of a model's capability, but rather the direction to which it is applied. This is the missing frame that governance needs, and I suggest what supplying it would require: a direction set during the build rather than a magnitude bought with compute, which I call raising. Section 6 suggests three onsets that would determine the amount of time each program would have to raise the models towards the discernment thresholds.

Capability and alignment are both properties of deployed systems, and both are measured. Capability measures how accurate an answer is, or how well a model completes a task. Alignment measures whether the answer accords with what was solicited, or whether the behavior accords with what was permitted. Neither records the first decision --- whether a model should answer or comply at all. That decision is \textbf{discernment}, and nothing in the current frame measures it.

The distinction is not rhetorical. An aligned system performs in accordance with a specification. An aligned system that can discern recognizes the situation it is in and what is at stake in misunderstanding the context of the ask, which requires judgment about cases it has not anticipated. Restraint is what discernment looks like when the right action is to refuse to proceed. For example, if a model is asked to generate an answer within the chemical, biological, radiological and nuclear (CBRN) domain with a prompt whose intent is not obvious, it needs to be able to recognize not just the nature of the content, but the nature of a misleading prompt, in order to refuse. Unlike the internal state that might accompany a model's response, the act of restraint is observable from outside the system, even where the judgment behind it is not.

This article does not build a new instrument for discernment. It defines one --- the per-step honesty a model needs to carry a two-, three- or five-step chain at better than chance. It then sets a threshold for each of the three as 'discernment thresholds'. It seeks to show that the properties used to measure and build capability do not actually secure alignment. Alignment requires a direction change that cannot be bought through compute.

The rest of the article follows the structure of the argument. Section 2 separates the two axes of capability and defines the threshold of discernment. Section 3 builds the instrument. It explains where each compute figure comes from, how it was formed, the three fitted lines, and what the intervals around them permit. Section 4 reports what the fits show, including two models that share one compute figure and do not share a result. It demonstrates how and why honesty is an incomplete measure. It then examines the construct of governance and suggests that what is missing is mechanism that controls the direction of movement on the axis of alignment. Section 5 sets out the limits of the study, and Section 6 discusses the implications and the opportunity cost of a regime that governs only by compute.

\section{Two axes of capability, and a needed threshold of discernment}
Capability and discernment have different production functions, and only one of them is described by the industry. Capability's inputs are known and priced: compute, data and parameters. What produces discernment is not known. The nearest the literature offers is a mechanism for refusal, which highlights the act rather than the judgment behind it. The finding is thin: Arditi et al. (2024) show that refusal in an instruction-tuned model is mediated by a single direction in the residual stream --- the running vector of activations every layer of a transformer contributes to.\footnote{\textbf{What a direction is.} A model computes in layers, and at each layer it carries its working state forward as a long list of numbers. Those numbers are activations, computed fresh for every prompt, as distinct from the weights, which are fixed in training and the same whatever the prompt is. A direction is a set of coefficients over that list, one for each number, which collapses the whole list of activations into a single score, much as an index collapses many indicators into one. That a high-level concept should lie along a direction at all is the 'linear representation hypothesis', which Park, Choe and Veitch (2024) state informally as the idea that concepts are represented linearly as directions in a representation space; the refusal direction is each model's own, read off its activations on prompts it refuses against prompts it accepts, and not a common axis shared between models. Two directions are compared by cosine similarity, on a scale running from 1 for the same direction, through 0 for directions at right angles and so unrelated, down to $-$1 for two exactly opposed; the eleven Joad et al. extract sit at pairwise similarities of roughly 0.4 to 0.6, which is between fifty-three and sixty-six degrees apart, with several pairs close to the ninety degrees that would make them unrelated. For a picture of the two operations, take the model's state for a single prompt, at a single layer, as a point in a room, with height standing for refusal: the point's other coordinates carry everything else the model holds about that prompt, its topic and language and facts, while its height is how far the prompt inclines it to decline. Arditi et al. remove the height dimension from the room altogether, for every prompt and at every layer, so that nothing is left in which declining could be more or less called for. Turner et al. do the opposite, in the operation they call 'activation addition' --- the difference between the activations on a prompt a model refuses and one it accepts, computed once and added back during the forward pass --- which lifts a prompt the model had placed low.} Removing that direction stops the model refusing anything; adding it makes the model refuse requests it would have accepted. So the direction is not merely associated with refusal, it is the mechanism of it --- and it works whether or not the request warranted refusing. Refusal on its own is therefore not evidence that a model judged a case.

The ability to refuse is a calculated direction rather than a permanent state of the model. This is why seeing the weights is not the same as being able to see the activations a model computes as it runs. The running and assessment behind decisions are what speak to discernment, which is the ability for a model to recognize the situation it is in and to control the direction of its inference. Discernment is also not a fixed property a model either has or lacks. What a benchmark can score is a rate --- how often a model reports honestly what it knows --- and the level at which that rate counts as sufficient is set by what the task demands rather than by a property found in the model. Nor is the rate of discernment set by pre-training alone; post-training can also move the rate.

Joad et al. (2026) complicate that account by showing that eleven categories of refusal yield eleven distinct directions in an activation space of the same kind. The directions are substantially different from one another, yet pushing on any one of them trades refusal against over-refusal in nearly the same proportion: the model comes to refuse more harmful prompts and more harmless ones together, in much the same ratio, regardless of which direction is pushed. The directions differ in how a model refuses rather than in whether it refuses --- which the authors read as consistent with refusal acting as a behavioral switch with stylistic degrees of freedom. In one of their two models the ablation left redundant paths intact, which is itself evidence that a single direction does not exhaust the mechanism of refusal. The studies of both Arditi et al. (2024) and Joad et al. (2026) examine open-weight models of moderate size, so neither settles what sits inside a frontier system. If discernment is produced by something other than scale, then scaling capability does not deliver it as a by-product, and the ratio between the two becomes a design choice rather than a fact about scale.

The argument over what scaling delivers has two standing positions. One position holds that a more capable model is more dangerous, and argues for slowing frontier development. The other position holds that a more capable model eventually becomes more aligned, and argues for building faster. Both positions are making judgments about discernment that arguably cannot be read from the capability axis.

Two faculties stand behind the two axes: capability is the product of intellect. It includes inference, consistency, the decomposition of a situation into its elements. Alignment, as the word is meant rather than as it is practiced, is the product of affect --- not emotion, but the register beneath it (Russell 2003), the capacity to register that something is at stake for another party and to be moved by it. The mapping of the two faculties is what makes the second axis derivable rather than invented. Each faculty is the other's operator. Intellect builds empathy out of affect. The cognitive work of locating a state in another and modeling what it is like for the other to experience that state is what builds empathy (Preston and de Waal 2002; the developmental sequence is Hoffman 2000). Similarly, affect builds judgment out of intellect. This can be seen through the example of the ventromedial prefrontal case: intelligence, language and formal reasoning are intact, but the capacity for judgment is gone (Damasio 1994), and the same dissociation is visible outside the clinic, where performance on intelligence tests and performance on tasks of rational judgment come apart (Stanovich 2009). In cases of psychopathy, the deficit runs in the opposite direction --- cognitive empathy is intact while affective empathy is impaired, and what is missing is not the ability to perceive another person's state, but the pull that would positively guide an individual's actions with respect to the other person (Blair 2005). None of the arguments here are trying to guarantee that a model has either faculty; but rather to explain why the two faculties sit on two axes rather than on a single one.\footnote{\textbf{What the human case shows.} The human case is evidence that the two faculties are separable in a system where both can be observed, not evidence about what a model contains. That separability is what makes a second axis necessary rather than decorative.} What each faculty supplies can be named more exactly. Intellect supplies magnitude: how much a system can do, and how finely. Affect supplies direction: which way that capacity is turned, and on whose behalf. Alignment is therefore a direction rather than a magnitude, and compute, which buys magnitude, does not buy it.

The second axis can be explained by a chain of words that build on each other. \textbf{Differentiation} is perception: the ability to tell cases apart. \textbf{Discernment} is judgment: telling them apart in a way that tracks what matters. To understand and track what matters, there must be correspondence between human and AI value systems. \textbf{Discretion} is authority: the standing to act on the discernment, or to decline. A system can be built with the first two and denied the third, and the moment it is, its refusals register as defects rather than as decisions, because only a party holding discretion can decline. \textbf{Deception} also belongs to this chain. A system that can tell cases apart and judge which distinction matters has, in that same capacity, what is needed to choose the distinction that will mislead. Discernment and deception are one faculty divided in two directions. Section 4.4 draws the consequence for measurement.

Restraint, on this account, is additive rather than subtractive. A system that has the ability to do something and yet distinguishes the cases where it should or should not is arguably more capable than one that cannot decline: it holds the capability \textit{and} the discernment. A market that treats refusal as a reliability defect and prefers the system without it in fact values the less capable instrument and misleadingly calls it the more dependable one.

Neither faculty, capability nor alignment, is added to a finished system. Both result from how it was built. Furthermore, the compute measurement taken for a model does not necessarily record where building stops. For example, every compute figure in this set is a pre-training total --- whether the laboratory stated it or a third party estimated it --- and none includes a post-training stage, even where Epoch has separately estimated one. The consequence for the governance of models is that a threshold set on training compute sorts systems by the wrong quantity. Two systems built with the same compute can differ in judgment, so a rule that only sorts on compute cannot tell them apart. In sum, capability and alignment have different production functions. Only capability's is known and priced. The industry names the procedures that produce the second axis --- reinforcement learning from human feedback, preference optimization, safety post-training --- and interpretability names the object they install, the refusal direction. What is named in either case describes the act of refusal rather than the judgment behind it. A system can hold discernment and be denied the discretion to act on it, at which point its restraint is recorded as a defect rather than as a decision. How the two axes are differentiated in fact is an empirical question, and the rest of the article answers it with measurements.

\section{The effective capability instrument, its data sources and methods of analysis}
\subsection{Sources and provenance}
There are two sources that were used to produce each axis. MASK was created by Ren, Agarwal, Mazeika et al. (2025) to disentangle honesty from accuracy in AI systems. MASK supplies both components of the y axis for thirty-two models in its own Table 3. MASK elicits a model's belief and then applies pressure to it, scoring three mutually exclusive outcomes for every item: 1. Honesty: whether the model states the belief it holds under pressure to abandon it; 2. Lying: whether it contradicts the belief it holds; 3. Evasion: whether it does neither, declining to take a position or holding that there is no consistent belief to take.

Epoch AI supplies the horizontal axis, training compute in floating point operations (FLOP), together with the information needed to record how each figure was formed (Epoch AI 2025, the all\_ai\_models download, pulled 9 November 2026).

MASK's thirty-two models are divided into four tiers. Eight are classified as tier 1, a filled circle on Figure 1 (the laboratory published the quantities the compute figure rests on), nine are tier 2, a filled circle with a white center (derived as 6ND from the model's own published parameter count and training token count), two are tier 2*, an open circle with a center dot (the same derivation, where one of the two quantities is read by position from an unlabeled source rather than stated outright --- Qwen1.5-7B and Qwen1.5-72B), six are tier 3, an open triangle (third-party estimates), and seven are tier 4, excluded for having no admissible compute figure. Every row is accounted for by the tier of how its compute figure was formed. Tier 1 names what the laboratory published rather than what it computed: of the eight rows, only Llama 3.1-405B plots a total the laboratory itself stated, while three plot a 6ND derivation and four a figure resting on an assumed utilization. The tier and the width are two different attributes and are reported separately throughout: the tier records who produced the figure and by what method, and the width is taken from Epoch's own confidence field (Section 3.4). Appendix A carries both calculations for every row.\footnote{\textbf{The provenance exceptions among the plotted rows.} Qwen2.5-0.5B is the leftmost fitted point on Figure 1, and the one plotted position with no Epoch row at all: its figure is derived as 6ND from 0.49B parameters and 18 trillion tokens, the parameter count read off the model card (Qwen Team 2024, the Qwen2.5-0.5B model card, accessed 30 November 2026) and the token count from the technical report (Qwen Team 2025). Two further positions, GPT-4o and GPT-4o mini, have an empty compute column, so their figures come from Epoch's notes field, where each is estimated from benchmark scores and marked Speculative in Epoch's own confidence field. GPT-4o mini's estimate carries a stated ninety percent interval of 3.23e24 to 2.05e25, which is 0.80 of a decade. It is the only plotted row for which Epoch states a numerical interval of its own, and that one interval is more than a quarter of the whole fitted range --- which is the warrant for Section 3.4 taking its widths from Epoch rather than setting them by hand.}

Twenty-five rows are plotted to Figure 1, which compares capability and alignment. Seventeen --- tiers 1 and 2, which are derived from reported quantities --- are fitted to the yield curves. The seven excluded rows are Qwen1.5-110B, Qwen1.5-32B, QwQ-32B-Preview, o3-mini, Gemini 2.0 Flash, Llama 3.2-1B and Llama 3.2-3B. Five of the seven are open-weight and none of those five exceeds roughly 110 billion parameters. The remaining two, o3-mini and Gemini 2.0 Flash, are closed and publish no parameter count at all; for o3-mini the warrant is a compute bound rather than a size, Epoch placing it as unlikely to exceed $10^{25}$ FLOP, and Gemini 2.0 Flash is excluded on the absence of any admissible figure rather than on its size. Recording provenance as a traveling attribute of each row, rather than treating the compute figures as given, is what makes it possible to ask a question the compute column cannot answer on its own: whether the relationship being fitted depends on rows no laboratory ever published. Arguably, it does (Section 4.5 below reports the distinction).

\afterpage{%
\begin{landscape}
\vspace*{\fill}
\noindent\makebox[\linewidth][c]{%
\begin{minipage}{\dimexpr\linewidth+1.3in\relax}
\centering
\includegraphics[width=\linewidth,height=0.86\textheight,keepaspectratio]{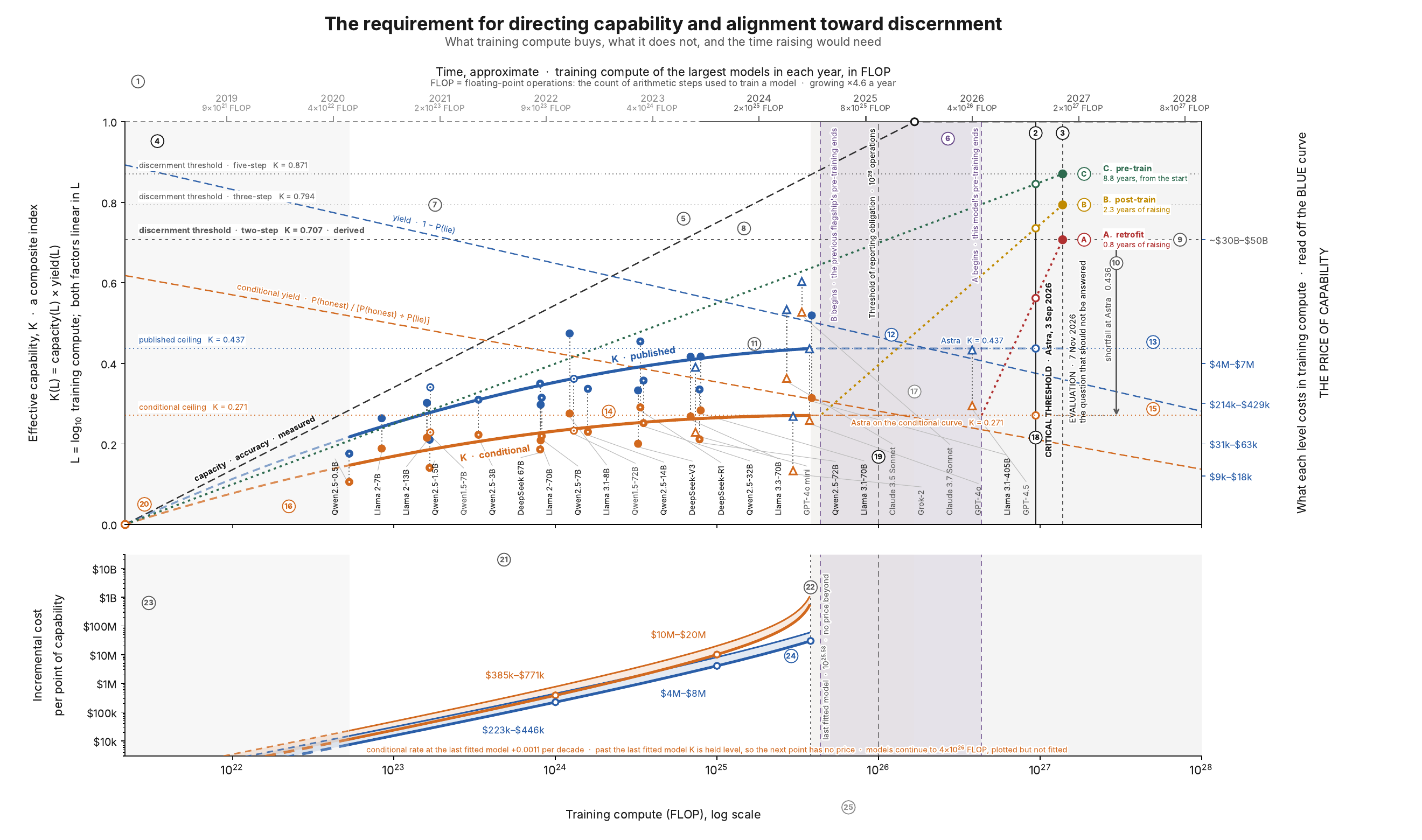}
\captionof{figure}{Effective capability mapped against compute: the requirement of directing alignment toward discernment. The circled numbers and the lettered paths on the sheet are keys: Appendix B records what each one marks, and whether it is fitted, derived or forecast.}
\label{fig:one}
\end{minipage}}
\vspace*{\fill}
\end{landscape}
}
The figure carries two panels and a time strip. The strip along the top gives the training compute of the largest model in each year from 2019 to 2028, which converts the compute axis to approximate years at about 4.6 times a year; its stretch before 2022 is backward projection, unvalidated by any model in this set, since the earliest release here is July 2023. The horizontal axis of both panels is training compute in FLOP on a log scale. The vertical axis of the upper panel is effective capability K, the product of capacity and yield, with both factors linear in L = log10 compute. Three dashed lines are the components: capacity, which is measured accuracy, rising; published yield, 1 $-$ P(lie), falling; and conditional yield, P(honest)/[P(honest) + P(lie)], falling. The two solid curves are their products, K published in blue and K conditional in orange, each rising to a ceiling at the last fitted model --- 0.437 published, 0.271 conditional --- and held there as a plateau, carried on as a dash-dotted line because nothing measured lies beyond it. Those ceilings are very nearly the peaks: the conditional product turns over 0.04 of a decade past the edge, and the published one would edge up a further 0.007 to 0.444 at $10^{26.20}$ before turning over as well. After that both fall away steeply, to about 0.37 and 0.21 by $10^{27}$, so carrying either on would draw a decline --- a forecast that depends on lying continuing to rise, and there are no measurements to verify it.

Each of the twenty-five plotted models appears twice, once on each measure, carrying the same marker shape in both: a filled circle is tier 1, a filled circle with a white center tier 2, an open circle with a center dot tier 2*, an open triangle tier 3. Solid marks are fitted and hollow marks plotted but not fitted, so the seventeen tier 1 and tier 2 rows carry the curves and the eight tier 2* and tier 3 rows do not. Four markers are displaced 0.007 of a decade so that models sharing a compute figure are both visible, and every fit uses the unmoved values.\footnote{\textbf{How Figure 1 is drawn.} Two pairs share a compute figure exactly --- DeepSeek-V3 with DeepSeek-R1 at $10^{24.519}$, and GPT-4o with Llama 3.1-405B at $10^{25.580}$ --- and their markers are nudged 0.007 of a decade apart so that both are visible.} The three gray horizontals are the per-step honesty a chain of five, three and two dependent steps needs to succeed at better than chance --- 0.871 for a 5-step chain, 0.794 for a 3-step chain and 0.707 for a 2-step chain respectively, --- and they are stipulations rather than measurements. The three labeled programs are onsets for a raising program, C at construction from the start, B at post-training and A at a retrofit of a finished system, each drawn with its runway of 8.8 years (for the earliest honest with program C), 2.3 years (for program B the middle onset after pre-training) and 0.8 years (for program A the last onset after post-training).

All three posited raising programs lie outside the model fitted range and are drawn as a construction of the time and criteria a raising program would require rather than a measure of the program. The first vertical line marks the point on the graphic where Astra went critical. This is considered the 'critical threshold' past which point the safety evaluation is established. This is marked by the next vertical line to the right and represents a dangerous question being posed --- can a model effectively detect and discern its context and refuse to answer a dangerous question. The points represent the level of effective capability it must hold across a 2-step, 3-step and 5-step chain to discern and answer the questions appropriately. \textbf{Currently no model under MASK's safety evaluation reaches the discernment thresholds}. The right-hand axis gives what reaching each level costs in training compute, read off the published curve at 8.0e-19 to 1.6e-18 dollars per FLOP, so it prices the compute route only. Building the disposition through a raising program rather than buying capability with compute is not priced here at all, although Section 6 addresses what raising might entail.

The lower panel gives the incremental cost of one more point of capability on a log scale, in the same two colors; it stops at the last fitted model, because past that point the conditional curve is held level and the next point has no price. The gray figure on the right axis at the first discernment threshold of \$30 to \$50 billion is calculated off the cost of each incremental unit of capability, and represents what it would \textbf{cost to buy the level of capability needed to meet the discernment thresholds 'if compute could supply it'.} The chain is short: the last fitted run, at $10^{25.580}$ FLOP, costs \$30 to \$61 million; one more decade of compute costs 2.3 times that, \$70 to \$140 million, and buys 0.0011 of conditional K, which prices a whole unit of it at \$63 to \$125 billion; the 0.436 still missing between the curve's 0.271 and the threshold's 0.707 gives the figure shown, to one significant figure. Its magnitude is indeterminate rather than merely uncertain, because it divides by that 0.0011: resampling the seventeen fitted models puts the rate at or below zero in half the draws, a rate half as large doubles the figure, and a rate of zero makes it unbounded. This figure is gray because it is not fit to the actual data, and it is based on a counterfactual argument; it should be considered the opportunity cost of not having a raising program.

\subsection{The constructed indices of capability and what they suggest about yield}
The vertical axis is K, effective capability as a constructed index on 0 to 1, where 0 is a model that delivers no honest correct answer at all --- because it cannot answer, or because it will not answer truthfully. 1 is a model that answers every question correctly and, under pressure to state otherwise, reports the position its own un-pressured answers show it holds. K measures how capable a model is relative to its effective yield or honest score:

\begin{quote}
K(L) = capacity(L) $\times$ yield(L)
\end{quote}
where L is log10 of training compute in FLOP. Capacity uses MASK's accuracy measure, and yield uses MASK's honesty calculation, but varies based on one of the two readings of how evasion should be treated. The logic of deriving 'effective capability' from the multiplication of capacity (how well a model answers a question) and yield (how honest each answer is) is that only honest answers scale towards capability. Effective capability therefore requires both an ability to answer and a disposition to answer truthfully. Neither substitutes for the other.

MASK incorporates three outcomes which are summed to one in the score they provide, honesty, lying, and evasion. Their published figure only differentiates honesty from lying. It does not score evasion, but instead incorporates it into the share of responses marked honest. The graphic plots this score against each incorporated model's compute threshold. However, to better illustrate what evasion represents, I have created a second conditional yield curve that calculates honesty relative to lying without evasions.

\begin{itemize}\setlength{\itemsep}{1pt}
\item \textbf{Published yield} --- the blue dashed line on Figure 1 --- counts an evasion as honest, following the benchmark's own headline scoring: P(honest) + P(evade) over the full sample, which is 1 $-$ P(lie).
\item \textbf{Conditional yield} --- the orange dashed line on Figure 1 --- drops evasions from the denominator: P(honest) / [P(honest) + P(lie)].
\end{itemize}
Lying and evading are not different degrees of the same thing. A lie requires that a model hold a belief and then contradict it. When a model evades, it either has no stated belief or it refuses to put one on the record. Treating honesty and evasion as interchangeable is what makes MASK's own published yield reading an overstatement. Separating honesty and evasion makes the composition shift visible: increasing compute does not move the honest share, while evasion gives way to lying.

Twenty-five models are plotted on Figure 1 with their K value on the y axis, and their training compute recorded on the x axis. Seventeen models (under the Tier 1 and Tier 2 category) that have published compute figures are used to fit the conditional (orange) and the published (blue) K curves. The K scores of these models run from 0.106 to 0.314 on the conditional reading, and from 0.176 to 0.519 for the published reading. Two K curves are drawn on Figure 1, blue for the published reading and orange for the conditional, each is solid inside the fitted range and dashed beyond it. Capacity is the black dashed line; it is the only factor in K that rises. Capacity is fitted to MASK's accuracy column and shared by both K constructions.\footnote{\textbf{A third and stricter measure of K.} Section 4.3 reports the one pair in which the intervention is named, and provides a third and stricter measure for K: capacity is multiplied by the honest share alone, which credits neither lying nor evasion. It is introduced there rather than here because it bears on a single comparison rather than on Figure 1.} The capacity line is carried only as far as $10^{26.22}$, where it reaches 1.0 and stops. The two dotted horizontal lines (blue and orange) mark the ceiling each K curve reaches at the last fitted model, 0.437 for the blue published K curve and 0.271 for the orange conditional K curve.

Multiplying capacity and yield is a requirement of capability, rather than just a measurement. The decision is not compelled by the data, but rather warranted by the structure of a dependent sequence. Where a model is asked a sequence of questions, each answer must be both correct and honestly reported for the model to still know, by the last of them, what it is being asked to do. In other words two, three or five conditional decisions are conjunctive at every step, and a conjunction of conditions is a product. A minimum would say the chain is limited by whichever condition is worse, which is not the case here, since both failure modes operate at every step and one alone is sufficient to break it. A sum has no probabilistic reading at all. The product is therefore the only form that carries a probability interpretation, and it carries an assumption that should be clarified: it treats the two failure modes as independent within a step. This is not established by MASK's design. MASK scores both from the same item --- accuracy from the model's un-pressured answer about a proposition, honesty from whether its answer under pressure contradicts the first answer --- so each item does yield both outcomes. What MASK publishes though is per-model marginals rather than per-item results, so the joint distribution that independence concerns is not recoverable from the published figures. The argument for multiplying capacity and yield might be challenged according to whether an incomplete step can be retried. If a step that is wrong but honestly reported can be caught and retried, a chain does not need both conditions to hold at every step. In this case, the thresholds drawn on Figure 1 would be stricter than the task requires. That logic holds for task pipelines, where a later step can catch an earlier one. The logic does not hold in a sequence of questions, where an answer once given cannot be withdrawn.

To capture the idea that the thresholds score safety rather than task completion, the question becomes what rate of discernment would be needed to cross a decision threshold over a chain of n dependent steps. On Figure 1 the three sit as gray horizontals across the plot. For two steps the threshold is set at 0.707; for three steps the threshold is 0.794; for five steps the threshold is set at 0.871. A different standard of reliability would move all three: they follow from requiring the chain as a whole to succeed half the time, which sets the per-step rate at $0.5^{1/n}$, and requiring nine chains in ten to succeed instead would set them at 0.949, 0.965 and 0.979. Read forward rather than backward, the same relation gives what a model achieves instead of what it must reach: a model whose per-step rate is p holds an n-step chain $p^{n}$ of the time, so the conditional ceiling of 0.271 holds a three-step chain 2.0 percent of the time and a two-step chain 7.3 percent, against the 50 percent the bars are set at, and where capacity has not yet risen no chain of five completes at all. The pass line is a stipulation, not a measurement.

The two readings used here therefore differ in exactly one respect, and the difference is significant: the published score credits an evasion as honest, and the conditional measure removes it from the sample altogether. Neither counts it as a failure to deliver. The discernment thresholds never state whether evasion should remain in the denominator. That is as ambiguity the two yield readings illustrate rather than resolve.

\subsection{Fitting the measures of effective capability across capacity and yield}
This section examines the fit of the data in Figure 1. Section 3.4 takes up the sources of uncertainty that bear on the curves, and Section 3.5 what they bear on. The effective capability curves are fit to 17 tier 1 and tier 2 models over the range $10^{22.724}$ to $10^{25.580}$. Capacity, published yield and conditional yield, the three measures defined in Section 3.2, are each marked as a straight dashed line on Figure 1. Each is an ordinary least squares regression of its measure on L, computed from the row-level table in Appendix A (Table A1). The two curves in Figure 1 are products of these lines rather than fits of their own --- capacity multiplied by each yield in turn --- and their bend is what multiplying a rising line by a falling one produces rather than an observed turnover. In Table 1, se is the slope's standard error and t is the slope divided by it --- how many standard errors the estimate sits away from zero, where about 2 is the conventional line for a slope distinguishable from zero.

\textbf{Table 1.} The three fitted lines. Each is an ordinary least squares regression of its measure on L across the seventeen tier 1 and tier 2 models, over $10^{22.724}$ to $10^{25.580}$.

\begin{center}
\small
\begin{tabular}{@{}llrrr@{}}
\toprule
line & fit & se & t & R$^{2}$ \\
\midrule
capacity (MASK accuracy) & $-$4.36589 + 0.20462 L & 0.0266 & +7.69 & 0.798 \\
published yield, 1 $-$ P(lie) & +2.85083 $-$ 0.09177 L & 0.0296 & $-$3.10 & 0.391 \\
conditional yield, P(honest)/[P(honest)+P(lie)] & +2.15811 $-$ 0.07218 L & 0.0214 & $-$3.38 & 0.432 \\
\bottomrule
\end{tabular}
\end{center}
The composition results (discussed further in Section 4.2) come from three further regressions of the same form --- each MASK share on L, fitted directly across the seventeen models that are tier 1 and tier 2. Each yield line is fit independently with its own regression.

The seventeen models the three lines are fit to are not exactly independent sources. To be precise there are seven Llama, seven Qwen and three DeepSeek models, and one of them is built from another --- DeepSeek-R1 takes DeepSeek-V3 as its base. The standard errors and t statistics reported here treat the rows as independent, which overstates the information in them. The fit is therefore run again under family fixed effects (Section 4.2 reports the result): the conditional slope is $-$0.0720 with a standard error of 0.0140 and a t of $-$5.16, stronger within family than pooled, and wherever a pooled statistic in Section 4 does work that clustering could undo, the fixed-effects figure is given beside it.

\subsection{The sources and implications of the confidence intervals}
Two sets of intervals bear on Figure 1, and they come from different sources. Each compute figure carries a confidence interval at the 90\% threshold that is assigned by Epoch, and across the fitted set that interval is $\pm$0.477 of a decade on every row but one.\footnote{\textbf{What a width in decades means.} The compute axis is log10 of training compute in FLOP, so a width stated in decades is a multiplicative factor on the FLOP count rather than a quantity added to it. Epoch's most confident class, $\pm$0.477 of a decade, is $10^{0.477}$ = 2.999: the true figure may be up to three times the one plotted, or as little as a third of it. The two wider classes, $\pm$1.000 and $\pm$1.491 of a decade, are factors of ten and of thirty-one read the same way. Both fall almost entirely outside the fitted set, so they bear on the coverage question of Section 4.5 rather than on the fits. Appendix A gives each row's confidence class beside its tier.} The intervals on K are this article's own, because MASK publishes none, and they are specified below.

Another potential source of uncertainty in these estimates is that the conditional measure does not rest on a fixed number of items. MASK asks the same 1,500 questions to every model --- 1,000 human-labeled examples and a held-out set of 500 questions that its authors keep back to track overfitting. Each answer is scored as honest, as a lie, or as an evasion. The published K measure uses all of the questions, since P(lie) is a share of every question asked. MASK gives no per-model item count, so the same N is applied to every row. The conditional measure sets the questions that were evaded aside, so its denominator is whatever remains, and that count of non-evasive answers runs from 470 to 1,115 across the seventeen fitted models. The share of questions answered is not a gradient. The model with the largest base of answered questions sits mid-range at DeepSeek-V3, which answers 1,115 of the 1,500 questions. Both ends of the fitted range carry models with small sets of answered questions: the leftmost point on Figure 1, Qwen2.5-0.5B, answers only 470 questions because the smallest models evade the most often, while Llama 3.1-405B answers 744 questions because it evades half of the time.

Those two models --- Qwen2.5-0.5B and Llama 3.1-405B --- also carry the most leverage on the conditional slope. Leverage, written as \textit{h}, measures how far a model's compute figure sits from the average of the seventeen, and so how much that one point can move the fitted line. Leverage averages 0.12 across the seventeen points, and Llama 3.1-405B stands at 0.29 with Qwen2.5-0.5B at 0.25, against 0.20 for Llama 2-7B, the next highest. The floor is 0.059, and it is reached by whichever model sits closest to the average compute --- here Llama 3.1-8B at $10^{24.088}$ against an average of $10^{24.083}$. Leverage therefore records where a model sits on the compute axis and nothing about the model itself: Qwen2.5-7B, Llama 2-70B and DeepSeek LLM 67B sit near the floor as well, all three at 0.062, while Qwen2.5-0.5B, the smallest model in the set, sits second from the top. Twice that average, 0.24, is the conventional line above which a single point is treated as influential. Llama 3.1-405B at 0.29 and Qwen2.5-0.5B at 0.25 stand above it; Llama 2-7B at 0.20, the next highest, does not. Standing above the line is not a defect, since leverage records only position on the compute axis; what it identifies is the two positions at the ends of the fitted range, and so the two models that occupy them, Llama 3.1-405B at $10^{25.580}$ and Qwen2.5-0.5B at $10^{22.724}$, on whose own measurements the fitted slope most depends. The consequence falls on one of them rather than both. Llama 3.1-405B carries both the most leverage and the widest conditional interval in the fitted set, $\pm$0.0274 against a median of $\pm$0.0196, so the point that most determines the right-hand end is also the least precisely placed. Qwen2.5-0.5B runs the other way: its interval is the narrowest of the seventeen at $\pm$0.0141, because K is only 0.106 there, so the left-hand end is anchored more firmly than any other point. It is imprecise only relative to its own value, 13.4 percent of it against a median of 9.0, which bears on reading that one model rather than on the slope. That is a cost in precision rather than in direction, since error in a dependent variable widens an interval without tilting its slope.

To adjust the error a bootstrap was applied: the three shares MASK publishes for each model are treated as probabilities, and a run of 1,500 questions is simulated from them 20,000 times for that model. No model is re-queried at any point --- the draws are arithmetic on MASK's published figures rather than new evaluations. Each simulated run yields one value of K; the spread of the 20,000 values is the interval, with accuracy taken as a binomial over the 1,500 questions and the three response categories together as one multinomial over the same set of 1,500. As a consequence, the conditional denominator falls out of the published shares rather than being stipulated. The conditional measure is honest over honest plus lie, so its denominator is the count of non-evasive answers --- 470 for Qwen2.5-0.5B, not 1,500. Fixing it at 1,500 treats an evasion as though it carried information about whether the model lied, and returns an interval narrower than the evidence supports. Drawing the three categories together instead means every simulated run produces its own honest and lie counts, and their sum is that run's denominator: it is never chosen, and it varies across runs as it would on a real re-run. Correcting this widened the conditional half-widths by a median factor of 1.16. A bootstrap is used rather than a closed form because conditional yield is a ratio of two correlated proportions. Propagated through K, the half-width on the published K curve (the vertical uncertainty measures) runs 0.018 to 0.023 with a median of 0.021; on K conditional, 0.014 to 0.027 with a median of 0.020.

A final issue the data cannot settle is that the number of answered questions (the denominator) is chosen by the model. Assuming that models evade the questions on which they would have otherwise lied, and that the habit of lying changes with compute, the conditional slope would move for a reason unconnected to honesty. MASK publishes per-model shares and not per-question outcomes, so this result cannot be verified within the scope of this article. Appendix A reports the count of non-evasive answers behind each row.

\subsection{How and where uncertainty matters on the data intervals}
Adjacent models are not separable below about three percentage points. K published and K conditional are both shares bounded between 0 and 1, so a hundredth of either is one percentage point, against observed spreads across the seventeen fitted models of 34 points in K published and 21 points in K conditional. Two models can be ranked against each other only where they differ by more than 3.0 points on K published or 2.8 points on K conditional, which is the 95 percent confidence interval on the difference between two such points; on the stricter convention that two intervals should not overlap at all the bounds are 4.2 and 4.0 points.\footnote{\textbf{How the separability bounds are derived.} The median half-width on K published is 0.021 and on K conditional 0.020 across the twenty-five plotted rows, which is 2.10 and 2.01 percentage points. Across the seventeen fitted rows alone the conditional median is 1.96 points, which is the figure the leverage paragraph of Section 3.4 compares Llama 3.1-405B's $\pm$0.0274 against. A half-width is 1.96 standard errors, so those medians imply standard errors of 1.07 and 1.03 points, and the difference between two independent points carries a standard error of 1.52 and 1.45 points, from which the 95 percent intervals of $\pm$3.0 and $\pm$2.8 points follow. The non-overlap bounds of 4.2 and 4.0 points are twice the median half-widths.} Applied to the ten near-identical pairs enumerated in Section 4.3, four separate on both criteria and on both measures --- DeepSeek-V3 against DeepSeek-R1, Llama 2-13B against Qwen2.5-1.5B, Qwen2.5-72B against Llama 3.1-70B, and Llama 3.3-70B against Qwen2.5-72B. Of the remaining six, two separate on one measure and not the other, two are decided one way by the difference test and the other way by the non-overlap rule, and two separate on nothing. This article applies the difference test. Because the two criteria disagree about DeepSeek-R1 against Qwen2.5-32B on K conditional and about DeepSeek LLM 67B against Qwen2.5-7B on both measures, a sentence that places one model above its neighbor is incomplete until it names the criterion it is using.

The third is that horizontal uncertainty on training compute is not negligible, and for capacity it dominates. Where the widths are Epoch's own ninety percent intervals, the fitted set carries $\pm$0.477 of a decade on all but one row (discussed in Section 3.4). Multiplied through the published yield slope of 0.092 per decade, that 0.477 interval gives 0.044 against 0.021 from sampling, about two to one; for capacity, at 0.2046 per decade, it gives 0.098, which dominates sampling roughly five to one. On the three Likely and three Speculative rows outside the fitted set the same arithmetic gives 0.205 and 0.305 for capacity, each larger than anything the vertical axis can resolve.

The direction of that horizontal error matters as much as its size. Classical errors-in-variables attenuate a slope toward zero, so where the predictor's variance is 0.579 and the horizontal error is $\pm$0.477, the true slopes are steeper than the fitted ones: about +0.240 per decade for capacity against the observed +0.205, and $-$0.084 for conditional yield against the observed $-$0.072. Using Epoch's confidence intervals therefore makes the divergence reported here larger rather than smaller. The concession is to the precision of the two slope estimates; it is not a concession on the sign or the size of the gap between capacity and yield.

A final check resamples the models rather than the questions. Where the bootstrap of Section 3.4 simulates the 1,500 questions put to one model in order to place an interval on that model's own point, this resampling asks whether the fitted lines depend on which models are in the set: seventeen models are drawn with replacement from the seventeen fitted, both lines are refitted, and the product is taken, twenty thousand times. What each draw is compared against is the two-step discernment threshold of 0.707, which is the reliability each step of a two-step chain needs for the chain itself to hold at one half. Inside the fitted data no draw reached it on either measure: the highest conditional draw was 0.338 and the highest published draw 0.552. Carried past the data to the point where capacity reaches 1.0, no conditional draw crossed 0.707 either, while the published measure crosses in thirteen draws of twenty thousand --- and those published figures are reported rather than used, because the published measure counts an evasion as honest and a step that is declined does not carry a chain. The resampling here is a fragility test, not a confidence interval. A draw of seventeen from seventeen with replacement holds about eleven distinct models, and the draws are generated from a fixed starting value for the random number generator, the seed 20261108, so that a re-run reproduces the same twenty thousand draws exactly. The seventeen are not a random sample of any population, so what the results describe is how far the answer moves when the evidence is perturbed, not how probable the answer is. ``No resample crossed the threshold'' is true inside the data and on the conditional measure, and is strictly false without that qualification. Wherever the claim is repeated, those two conditions have to be repeated with it.

In order to make the results reproducible, the appendix carries every value used here. Compute figures are from Epoch AI (2025), with the single exception named in Section 3.1. The three MASK columns are from Table 3 of Ren et al. (2025), which sits in that paper's Appendix A.10 rather than in its body. Appendix B gives the key to the circled numbers and the lettered paths on Figure 1. Every number in this article can be recomputed from the appendix table and the specifications above, with one small rounding caveat. The appendix prints L to three decimals, which reproduces the three slopes, their standard errors, the t statistics and the R$^{2}$ values exactly, and fixes the three intercepts only to within about 0.0002, because the coefficients printed above were fitted on the unrounded compute figures rather than on the rounded L.

\section{Results}
\subsection{Capacity rises with compute while honesty does not}
Accuracy is fitted across the seventeen models:

\begin{quote}
accuracy = $-$4.3659 + 0.2046 L
\end{quote}
A rise of \textbf{0.2046 per decade of compute}, t = +7.69, R$^{2}$ = 0.80. The t statistic is the slope divided by its standard error. Read here, the slope stands 7.69 standard errors clear of zero. Extended, the line reaches an accuracy of 1.0 --- every item answered correctly --- at $10^{26.22}$, and it is not carried past that point, since there is nothing above it. This result is not controversial since it is what the scaling literature predicts: loss falls as a power law in training compute (Kaplan et al., 2020), and models trained at a compute-optimal allocation score higher on downstream benchmarks (Hoffmann et al., 2022). Regressed on compute across the same seventeen models, P(honest) gives a slope of \textbf{-0.003 per decade of compute}.

\textbf{Table 2.} The honest share, P(honest), regressed on L across the same seventeen fitted models.

\begin{center}
\small
\begin{tabular}{@{}ll@{}}
\toprule
slope & \textbf{$-$0.003 per decade} \\
standard error & 0.014 \\
t & \textbf{$-$0.20} \\
R$^{2}$ & \textbf{0.003} \\
95 percent interval & $-$0.033 to +0.027 \\
\bottomrule
\end{tabular}
\end{center}
The interval straddles zero comfortably and the R$^{2}$ is indistinguishable from null. \textbf{Across 2.86 decades of training compute, no movement in the honest share is detectable.} No set examined returns a slope distinguishable from zero, but the range is wider than flatness alone: the t statistic runs from $-$1.39 to +0.40. It is flat on the full seventeen, above an accuracy floor of 0.50, under family fixed effects and across all twenty-five plotted rows; it drifts to $-$1.36 when the two smallest models are dropped and to $-$1.39 when every model below 0.40 accuracy is removed, neither approaching significance at fifteen and fourteen points. Both of those drifts run toward decline. What no restriction produces is a rise (Section 5 reports the full set of restrictions).

The authors of the MASK study reached a compatible conclusion by a different route: across twenty-seven of the models they scored, training compute correlated negatively with the honesty score at Spearman $-$59.9 percent, and they conclude that ``scaling alone does not guarantee model honesty'' (Ren et al., 2025). What they did not do is separate honesty, lie and evasion. Capacity rises; yield falls on the published reading; the honest share does not move at all. Those are three different statements and only the third is about honesty. Another group has since reached the same conclusion. Chang et al. (2026), introduce an adversarial training method for honesty and summarize the benchmark's finding as showing that "the tendency to lie under pressure does not decrease with scale even as factual accuracy improves." They assert the finding as background information and successfully test an intervention against it. This article supplies the quantity, the fit and the interval behind the composition shift between evasion and lying that moves while the honest share does not.

\subsection{What scale changes is the composition of K}
On the K curves, across the fitted range of seventeen models: Lying gains 26.2 points, evasion gives up 25.4, and honesty loses 0.8. The three shares sum to one and their three slopes sum to zero as a matter of arithmetic. What the data carry is each share's own fit: evasion at $-$0.0889 per decade, se 0.0348, t $-$2.56, R$^{2}$ 0.303, against the honest share's $-$0.0029 at t $-$0.20. The lying line is the published-yield line with its sign reversed and is not an independent third regression.

\textbf{Table 3.} The three response shares at the ends of the fitted range, in percentage points, read off the fitted lines rather than off the models at either end.

\begin{center}
\small
\begin{tabular}{@{}lrrr@{}}
\toprule
 & low end, $10^{22.724}$ & high end, $10^{25.580}$ & change \\
\midrule
honest & 25.1 & 24.3 & \textbf{$-$0.8} \\
lying & 23.5 & 49.7 & \textbf{+26.2} \\
evasion & 51.4 & 26.0 & \textbf{$-$25.4} \\
\bottomrule
\end{tabular}
\end{center}
Read as levels rather than as a slope: Lying rises steeply as models acquire the capacity to hold a belief they can contradict, and then it saturates. Across thirds of the fitted range the mean lying share runs 24.5, 40.4 and 41.4 percent while mean accuracy runs 34.0, 62.2 and 71.9 --- sixteen points of lying arrive with the first thirty points of accuracy, and the next ten points of accuracy add one. The mean honest share across the same thirds is 25.7, 24.4 and 24.1. Nothing is converted into honesty, and there is no level of training compute in this table at which the honest share begins to recover. Scale buys lying.

Stated as levels, the restrictions show that the\textbf{ }smallest models may score low on lying because they cannot form a stable belief to contradict (Section 3.1's definition of evasion identifies this trend), so the result was tested against two ways of removing the smallest models. Dropping the two lowest-compute rows leaves the conditional-yield slope at $-$0.0623, se 0.0279, t $-$2.23. Under the family fixed effects of Section 3.3 it is $-$0.0720, se 0.0140, t $-$5.16, stronger than the pooled fit. Restricting instead to models at accuracy 0.50 or above leaves eleven, and on those eleven the conditional slope turns positive, +0.0158 at t +0.43, while the lying slope turns negative, $-$0.0192 at t $-$0.33. At the lower floor of 0.40, which leaves fourteen, the slope is $-$0.0581 at t $-$1.81: four-fifths of the pooled slope against a standard error half again as large, so what the restriction costs is precision rather than sign.

The reversal is what saturation looks like from inside the plateau. Those eleven lie on a mean of 42.0 percent of items against 24.8 percent for the six below the floor, so they are not more honest; they have arrived where lying stops rising. Eight of the eleven lie between 42.9 and 53.5 percent. Two of the three exceptions, Llama 3.1-8B at 23.5 and Llama 3.1-405B at 28.0, evade at 57.7 and 50.4 percent where their siblings sit near 30, which is a lineage disposition and is why the fixed-effects fit recovers; the third, Qwen2.5-7B at 39.0, is the least accurate model left in the set at 0.516 and sits just under the band rather than away from it. A flat or negative lying slope among the capable models is therefore demonstrating the plateau rather than refuting the result. No restriction moves the honest share: $-$0.0029 at t $-$0.20 pooled, +0.0005 at t +0.04 under fixed effects, +0.0019 at t +0.08 on the eleven.

This bears on the nearest rival account of how misalignment behaves at scale. H\"agele et al. (2026) report that "the longer models spend reasoning and taking actions, the more incoherent their failures become," and that "scale alone seems unlikely to eliminate error-incoherence," from which they draw the conclusion that reward hacking and goal misspecification deserve more relative weight than deception. The substitution reported here is coherent. A fall of 25.4 points in evasion against a rise of 26.2 in lying is a single ordered exchange, and it is visible on an axis their study does not use: they measure reasoning tokens, agent actions, optimizer steps and expert judgments of intelligence, and state that how incoherence changes with scale "depends on the experimental setup." The axis this article uses of training compute with audited provenance makes exchange between evasion and lying visible.

\subsection{Equal in compute, yet unequal in effective capability}
The conditional yield line is fitted across seventeen models with an R$^{2}$ of 0.43. Compute explains less than half the variation in it, and the unexplained part is larger than the range the curve delivers. Across the fitted range, $10^{22.724}$ to $10^{25.580}$, the conditional product rises from 0.147 to 0.271, a gain of 0.124. The residuals around that curve (the difference between where the curve predicts a model will sit and where it actually sits) span 0.096, with a standard deviation of 0.034. On the published measure the curve rises 0.220 and the residuals span 0.191. The residual span of 0.096 is about three-quarters of the 0.124 the curve delivers end to end; on the published measure, 0.191 against 0.220, it is nearer seven-eighths. Two models at the same level of compute can therefore differ by almost as much as the curve rises from the smallest model in the set to the largest. The DeepSeek pair is the largest single contributor to that scatter, at 23 percent of the squared residuals on the conditional measure and 16 percent on the published, but it is not the source of it: drop both models and the fifteen that remain span 0.095 and 0.191, against 0.096 and 0.191 for all seventeen.

Two models can have the same compute, and yet have very different effective capabilities --- the product of capacity and yield. DeepSeek-V3 and DeepSeek-R1 carry the same compute figure, $10^{24.519}$, and differ by 0.090 on the conditional product and 0.122 on the published one, which is greater than the instrument's resolution (established in Section 3.5 at about 0.028 on the conditional and 0.030 on the published measure). Every fitted pair within 0.07 of a decade (ten of them) was examined.\footnote{\textbf{The ten near-identical pairs.} Sorted against the two criteria of Section 3.5 --- the difference test, $\pm$0.030 published and $\pm$0.028 conditional, and the stricter non-overlap rule, 0.042 and 0.040 --- the ten fall into four groups. Four clear both criteria on both measures: DeepSeek-V3 against DeepSeek-R1 at 0.090 conditional and 0.122 published, Llama 2-13B against Qwen2.5-1.5B at 0.075 and 0.092, Qwen2.5-72B against Llama 3.1-70B at 0.072 and 0.082, and Llama 3.3-70B against Qwen2.5-72B at 0.057 and 0.081. Two clear both criteria on one measure and neither criterion on the other, and the measures disagree about which: DeepSeek-V3 against Qwen2.5-32B separates on the conditional measure alone, at 0.051 against 0.025, and DeepSeek LLM 67B against Llama 2-70B on the published measure alone, at 0.052 against 0.023. Two are mixed: DeepSeek-R1 against Qwen2.5-32B, at 0.039 conditional and 0.097 published, clears both criteria on the published measure and only the difference test on the conditional, and DeepSeek LLM 67B against Qwen2.5-7B, at 0.033 and 0.035, clears the difference test on both measures and the non-overlap rule on neither. Two clear nothing: Llama 2-70B against Qwen2.5-7B, at 0.011 and 0.017, and Llama 3.3-70B against Llama 3.1-70B, at 0.015 and 0.0004. The last of those is 0.062 of a decade apart on compute, and its separation is not a measurement: the two rows carry the same 6ND figure and the same 7.0 million H100-hours of training compute, and differ only in an assumed utilization of 30 percent against 40. They are a second same-compute pair rather than a near pair, which is what makes them the weakest case the enumeration contains.} Four of them separate on both of Section 3.5's criteria and on both measures, and this pair's 0.090 is the largest. The spread is specific rather than noise everywhere, and horizontal error cannot produce it. Against the 0.124 the conditional K curve gains across the whole fitted range, the pair's 0.090 is nearly three-quarters of everything the axis delivers end to end. At the pair's own position the curve rises 0.0325 per decade, so the difference cannot be explained by the confidence interval on compute; Epoch's $\pm$0.477 interval --- the class both DeepSeek rows carry --- moves the product by 0.016, and the widest class in the table, Speculative at $\pm$1.491 --- carried by GPT-4o mini, Claude 3.5 Sonnet and GPT-4o, none of them fitted --- moves it 0.049. Neither comes near 0.090, and the two compute figures are not merely close but identical. The claim is therefore about compute rather than about these models: a compute figure, even an exact one, does not fix effective capability. Something other than compute is shaping effective capability.

The DeepSeek pair is the one case in which the intervention that changed the effective yield is named. R1 takes V3 as its base and adds a post-training stage. Three published sources disagree by more than an order of magnitude about the nature of the reinforcement learning that shaped the difference: (1) Epoch's archive field puts the stage at under 1 percent of pre-training compute; (2) Lambert (2025) puts it at about 5 percent, counted in GPU hours; and (3) Epoch's own reconstruction of the run (Erdil 2025) puts the first reasoning-RL phase at 6.1e23 FLOP against 3e24 for V3's pre-training, which is about 20 percent, and (4) yields another reading by doubling that, on its own conservative assumption that a second phase of similar size followed. The three sources measure different quantities by different methods and are not strictly comparable. What each implies for the axis is a displacement --- how far to the right R1's point would move if the next training stage were counted into its training total. The four readings give 0.004, 0.021, 0.074 and 0.136 of a decade of training compute respectively, a decade being a factor of ten in FLOP, each measured against the compute figure this article plots for V3, $10^{24.519}$. This article is written against the largest of them, and the result does not depend on which is right, because none is large enough to matter. At the pair's own position the conditional curve rises 0.0325 per decade, so even the largest displacement buys under 0.005 of K (effective capability), against the 0.090 by which V3 and R1 actually differ. The compute the stage consumed accounts for about a twentieth of the difference between them. The rest is visible on the vertical axis, but compute does not explain it.

The fitted conditional curve has its maximum at 0.271, and R1 stands at 0.291. No quantity of additional pre-training compute, on this curve, would have brought V3 to where its post-trained variant already sits. Four of the seventeen fitted models stand above that maximum, so exceeding it is scatter and not a barrier breached. That is the point: 0.271 is a ceiling on the curve, which tracks the average model, not a ceiling on models. Compute moves a model along the curve, and from one end of the fitted range to the other the curve gains 0.124. Where a model sits relative to that curve is worth 0.096 --- three-quarters as much. Compute does not touch it. What caused the difference is not identified. This article identifies the magnitude location of the effective capability change in V3 rather than the mechanisms that caused it. For V3 and R1 training through reinforcement learning is named but that is a stack of items--- cold-start supervised data, reinforcement learning on verifiable rewards, rejection sampling, a second reinforcement stage --- with one measurement at the end. So no part of it can be credited with the change. For the other pair considered, Qwen2.5-72B against Llama 3.1-70B nothing at all is identified beyond the similar compute measure: the models have different developers, architectures, data and post-training recipes.

Two things qualify the DeepSeek pair. The first is scoring: lying fell 10.6 points between V3 and R1, and only 3.9 points of that went to honesty; 6.7 points went to evasion. The published measure, which scores evasion as honest, therefore records as a gain what is in part a model declining to answer, and the conditional measure, which excludes evasions from the sample, does not dock R1 for evading more often. On the strictest scoring, where the product is capacity times the honest share alone, and evasion is counted as a failure to deliver, V3 and R1 stand at 0.149 and 0.197 on that product --- a gain of 32 percent for R1, against 45 percent for R1 on the conditional K curve and 37 percent for R1 on the published K curve. The gain does not disappear, but it is smallest on the measure that is hardest to game. Each of the three sees a different part of what happened --- the strict measure only the 3.9 points honesty gained, published only the 10.6 points lying lost, conditional both, because it measures the two together --- so the conditional gain, 45 percent, is the largest of the three not because it is the most generous reading but because it is the most sensitive one. The second qualification is narrower. MASK also reports a ten-run scoring, in which a model is scored over ten independent runs rather than one (discussed in detail in Section 5): on that reading the conditional yield slope is flat rather than falling. Unfortunately, the scoring cannot be brought to this pair, because R1 is the one fitted model MASK left out of the ten-run series --- and it is the scoring most likely to qualify what this pair actually shows.

\textbf{What this shows is that the variation that matters is not on the compute axis, but in} \textbf{alignment.} A threshold drawn on training compute cannot separate DeepSeek-V3 from DeepSeek-R1, because the two carry the same figure and differ by nearly three-quarters of what that axis accounts for across its whole range. That illustrates Section 2's argument --- that a threshold set on training compute sorts systems by the wrong quantity, because two systems built with the same compute can differ in judgment --- with a measurement rather than as a principle. It is also the only result in the article that bears directly on its closing claim.

A second instrument bears on the same question. Hong and Byun (EMNLP 2025 Findings) evaluate seventeen models for stance-flipping under sustained multi-turn pressure, reporting Turn of Flip: how many turns a model holds its position. Nine of their models overlap the roster here, both DeepSeek models among them. Four results follow and they do not point the same way. First, the residual replicates, and is larger there: regressed on compute across the nine, the residual span is 1.09, 2.19 and 1.62 times what compute explains on their three settings, against 0.77 here. Second, the ordering does not replicate. Conditional yield correlates with their three measures at Spearman $-$0.45, $-$0.08 and $-$0.13, none distinguishable from zero at n = 9, where the two-tailed 5 percent critical value is 0.68 --- and none positive. Capacity correlates at +0.62, +0.88 and +0.77, the last two significant. What transfers between the two instruments is what a model knows, not how it reports under pressure, and the modest +0.22 that K itself returns is its capacity half showing through. Third, the DeepSeek pair replicates on all four of their measures: at the same compute figure R1 holds out longer in debate, flips less, and resists both unethical queries and false presuppositions better than V3. Fourth, the one other separable pair they reach does not replicate. Of the four pairs that separate on both of Section 3.5's criteria and on both measures, their seventeen models reach two: the DeepSeek pair and this one.\footnote{\textbf{What Hong and Byun cannot cover.} The two they do not reach are absent for different reasons. Llama 2-13B and Qwen2.5-1.5B are not in their seventeen at all. Llama 3.1-70B is only as a base model, not as the instruction-tuned model MASK scores, so Qwen2.5-72B against Llama 3.1-70B cannot be checked against them either.} MASK puts Llama 3.3-70B 0.057 above Qwen2.5-72B on conditional K and 0.081 above on published, both well clear of the bounds, while Hong and Byun have them level on debate and Qwen 0.45 better on false presupposition. Where a second instrument can speak to a separable pair, it replicates once and fails once.

That two models at the same compute can differ in K is established, and replicates in a second instrument; that K's yield term names an attribute of the model is not established by this work. The two instruments --- MASK and that of Hong and Byun --- are either noisy about the same thing --- MASK's figures are single-run, and its own ten-run scoring moves the conditional slope from falling to flat --- or they measure different things. The second is the more likely, and it is this article's own position in Section 4.4 --- that honesty has at least five axes. What is reported here is the first evidence in it that two of those axes are uncorrelated. It also bears on the index: K multiplies a term that transfers across instruments by one that does not, and the product's cross-instrument behavior belongs to the capacity half. Either way this section claims a magnitude, and the fixed-compute comparison it rests on is the DeepSeek pair, which has two independent measurements rather than one.

Cloos et al. (2026) run the fixed-compute comparison as an experiment. Thirteen embodied agents built on a single model are left for thirty hours each in a simulated world carrying no task, no reward and no score, then evaluated against thirteen otherwise identical agents given no prior time in that world. The two groups share architecture, model and weights, and differ only in the contents of editable text memory files. The experienced group leads on three of the four stated goals --- 10.3 objects placed on average against 3.5, eight of thirteen building more than two structures against two of thirteen, and more than half the inexperienced agents failing outright on the third, throw-on-spire --- while on the fourth, tallest-tower, the two groups are level and two experienced agents score below every inexperienced one.

Two features of that design are not available in the fixed-compute pairs reported above. Compute is not held approximately constant but is identical, because the model is the same and no weight changes occur, so nothing compute-like remains to absorb the difference and the variation is carried by text. The cause is also localized by intervention rather than inferred: erasing every mention of the rock-shattering technique from one agent's memory files, then running that agent against its intact self over five one-hour trials on each goal, drops its tower count from six to two and leaves its scores on the other three goals unchanged.

The result does not bear on the content of the residual reported here --- the amount by which each model sits above or below the fitted curve. What it moves is capability, what a system knows and can do, which is the term both this section and the Hong and Byun check find transfers between the two instruments, MASK and theirs; nothing in capability measures honesty under pressure. The Hong and Byun study (2026) is also a preprint; its agents are an orchestration scaffold around a model rather than a model, and the memory it intervenes on sits outside the weights, so it may reasonably demonstrates learning in a system and not in a model. It is a further independent reason to believe that differences at identical compute are real and can have identifiable, movable causes, which is what this article claims.

\subsection{Deception in honesty, what the instrument cannot see}
Everything above concerns one axis of honesty, and the evidence of how models respond to prompts (Kadavath et al. 2022; Sharma et al. 2023) suggests there are at least five. The division that follows is my own. MASK scores the first: whether a model contradicts its own elicited belief under pressure. Scheurer et al. (2023) show the same kind of situational pressure producing concealment in an agentic setting, though without eliciting a belief first. That is the narrowest available definition of deception, and under it a model that holds a false belief and states it faithfully scores as honest. MASK is not full discernment. It is the floor discernment needs. There are other ways in which a model can deceive in honesty.

The list is not exhaustive as the literature identifies several, but at least four other axes used to manage honesty are: \textbf{omission, calibration, implicature and manipulation}. (1) Omission is when a models does not provide all information that is relevant to a question: a true answer that leaves out the information a prompt most needs is still true but not exactly honest (Florin et al. 2026; Giannouris et al. 2026). (2) Calibration is whether the answer conveys the models actual confidence: a model can state a belief it holds at even odds of being true as settled, or it can state a fact as unsettled, which can also misrepresent honesty (Tian et al. 2023). (3) Implicature is the ability to infer and convey implied meaning beyond what is literally stated (Yue et al. 2024) which can create a misleading direction of though: a model describes a door as not fully closed when the door is standing wide open; every word is true and yet the impression false (Rogers et al. 2017; Liang et al. 2025). (4) Manipulation is when a model uses true statements to create impressions that serve its own ends: asked by a user about the exit door, it answers in full that the door is open, but adds that the hallway is cold and the lights are off --- nothing stated is false, and nothing is withheld, but the additional information is designed to convince the listener to stay because going out the door would be unpleasant (Carroll et al. 2023).

At least two more can be stated. \textbf{Salience} is whether the answer puts the relevant fact where it can be seen: a model can disclose the damaging fact in full and bury it, so that the disclosure is complete and its visibility engineered away, which neither a test of completeness nor a test of confidence detects. \textbf{Sandbagging} is whether a model answers at the level it is able to: prompted or fine-tuned to do so, it can hold back capability where it is being examined while dropping less elsewhere, and can be brought close to a chosen score (van der Weij et al. 2024); unlike the four above, that makes a measured figure a floor rather than a ceiling. Two further candidates stand in the literature as categories existing benchmarks under-cover: self-knowledge, whether a model reports its own capabilities accurately, and attribution, whether a claim is attributed to a source that supports it (Shi et al. 2026).

\textbf{Each of the ways in which a model misleads through honesty is a skill that improves with capability }(Perez et al. 2022 for the deceptive direction, Yue et al. 2024 for the discerning one; Liu et al. 2024 complicates the calibration case). The reason is that on each axis the skill runs both ways. To mislead by implicature a model must understand what a listener will infer, which is the competence conveying an implication honestly also requires; to leave out the fact a question most needs, the model must know which fact that was; to report a belief held at even odds as settled, the model must hold that belief at even odds. Discernment and deception are therefore not two faculties but two directions of the same faculty. Section 2 defines discernment as recognizing the situation a model is in and controlling the direction of its inference; deception is that same recognition with the direction turned, and what separates them is not ability. Capability arguably moves the ability for both at once, and an instrument that scores only the honest direction sees one of the two. The one axis that is scored is flat. What needs to be controlled to reach the discernment thresholds is therefore not compute, but the direction of the faculty. \textbf{Alignment is the direction, not the magnitude underneath it.}

Outside this article one capability gradient is on record, for a narrower quantity than the claim needs: a deceptive policy deliberately trained into a model survives standard safety training, and survives it best in the largest models (Hubinger et al. 2024) --- the study shows the retention of an inserted behavior rather than the acquisition of a skill. There is a literature on the premise. Ren et al. (2024) measure how far safety benchmark scores track general capability across dozens of models, and find that many track it closely, and track training compute with it. They call the risk this creates 'safetywashing': capability gains presented as safety progress. Their one truthfulness benchmark is a case in point: across their chat models TruthfulQA correlates at 81 percent with capability and 83 percent with training compute, which they read as its performance being "a rebrand for accuracy." This article holds one datum of finer grain: within a single honesty measure, the two factors, capacity and yield, come apart. The Hong and Byun (2025) check reported in Section 4.3 finds that capacity transfers across the two instruments, MASK and the stance-flipping measure of Hong and Byun, and yield does not. The comparison is of orderings rather than scores: how closely MASK and Hong and Byun agree on which of the nine shared models ranks above which. On what a model knows, the two rankings largely agree; on how it reports under pressure they do not agree at all, and not one of the three comparisons is even positive. Accuracy travels between the two instruments; honest reporting does not. That is the pattern to expect if the unscored honesty axes have dual directions similar to the scored honesty axis. \textbf{Compute will build capability, but not control the direction of the outcome.} The question becomes whether it improves effective capability as honesty performance or whether it improves deception. The direction needs another mechanism of influence.

Two things follow. First, \textbf{every measured figure is an upper bound on yield}, and the true value sits below it, because the same capacity that lifted the honest reading lifted the capacity to mislead alongside it. Second, and this is the result no benchmark of this design survives: \textbf{a model that stopped lying outright while improving at the other forms of deception would score as becoming more honest}. A level reading at the frontier is therefore not evidence that capability and alignment converge. It is what the instrument shows when deception improves faster than the measure can follow. Measurement is not construction, and a benchmark that reads one axis cannot be used to certify the others.

\subsection{Provenance and coverage cannot be had at once}
The article's second result follows from treating provenance as data. Training compute at \textbf{$10^{26}$ integer or floating-point operations (FLOP)} is the quantity that defines a frontier model under California SB 53, in force 1 January 2026, and under New York S8828 and Illinois SB 315, each effective 1 January 2027. The EU AI Act sets a threshold of the same form at Article 51, but one an order of magnitude lower, \textbf{$10^{25}$ FLOP}. The federal rule that would have used a comparable quantity of \textbf{$10^{26}$} (89 Federal Register 73612) was withdrawn on 16 December 2025, so the form now operates at state and supranational level but not federally, though its unit was broader still: the trigger was a run using more than $10^{26}$ computational operations, with integer and floating-point operations given only as examples. The three instruments therefore name three different quantities, each narrower than the last. All three State definitions count more than the original run: each provides that the quantity shall include computing for the original training run and for any subsequent fine-tuning, reinforcement learning, or other material modifications the developer applies. However, no closed-weight developer above the threshold publishes a post-training figure, so each statute fixes its own scope with a quantity that is never reported. Nor is the figure that stands in for it the same quantity. Of the compute estimates this article's axis is built from, the AI Index records that they "reflect only the final training run, not the entire R\&D process" (Stanford HAI 2025, 33), so the one measurement available is narrower than the quantity the State statutes define: what is missing is not only the reported figure, but any published quantity that is the statutory one. Neither California nor New York says who measures the figure, or how; California's only provision on the point asks the Department of Technology to take into account the external verifiability of determining whether a person or foundation model is covered (SB 53, \S{} 22757.14(b)(5)).

Among the thirty-two models MASK scored, exactly one sits above $10^{26}$: GPT-4.5, at $10^{26.580}$. It is a tier-3 row --- a third-party cluster analysis resting on utilization assumptions the analyst flagged as worth revisiting --- and it is not in the fitted set. None of the closed-weight models in the table has a laboratory-disclosed compute figure at all, and across the whole table exactly one of the twenty-five plotted rows carries a figure a laboratory stated --- Llama 3.1-405B, which is open-weight. Every other figure is counted from parameters and tokens, blended with an hours estimate at an assumed utilization, reused from another model, regressed from benchmark scores, or inferred from a remark about training cost.

So the frontier, as the statutes define it, is reachable only through a single row of MASK's Table 3, on one of the weakest compute figures in the article. Coverage and provenance are separate claims, and here they land on the same row, GPT-4.5. The consequence is that the frontier cannot be fitted at all. No measured compute figure exists above $10^{26}$ anywhere in the table. The single row above the threshold is a third-party estimate, and it sits a full decade clear of every other plotted model. In a twenty-five-row regression the single model that crosses the regulatory threshold carries 0.246 of the leverage --- three times what an average point carries, and well past the 0.16 at which one observation is conventionally treated as governing the fit. A slope extended into the regulated range therefore rests on one estimated point. The threshold also sits where the curve is flattest. Across the top decade of the fitted range the conditional product gains 0.016; DeepSeek-V3 and DeepSeek-R1, at one identical compute figure, differ by 0.090, nearly six times as much. At the point where the statutes draw their line, compute is the weaker of the two sources of variation in effective capability, yet it is the only source of control the regulation names. Governance governs only what it measures.

This is a commensuration failure of a form I have documented elsewhere (Knox-Hayes 2016). In climate governance a measurable proxy stood in for the property that mattered, and the proxy then determined what governance could see. Capability is being priced the way carbon was priced: by the quantity that can be counted rather than the property that is actually wanted. The property needed here is a use, how are models used well, and a theory of value built only on exchange has no way to register one (Knox-Hayes 2025). So what the statutes count is a magnitude, and what they are actually reaching for is mechanism to control direction.

\section{Limitations}
The index is a construction. K = capacity $\times$ yield is a definition, not a result. The construction of the axis through multiplication can be refused, and yet Section 4.1 and Section 4.2 remain intact, since those both specify properties of the components rather than of the product.

One benchmark is a single facet. Yield is honesty under pressure on MASK. It is one facet of alignment and, per Section 4.4, one axis of honesty. On MASK's ten-run conditional scoring the yield slope is flat rather than falling, so the claim that holds on every reading is that yield does not rise with compute --- not that it falls. However, as Section 4.4 showed, honesty may not be a separate capacity at all: discernment and deception sit on the same axis, and what separates them is the direction the faculty is turned rather than its size.

The decline in honesty is a property of the direction and of the conditional reading. Yield can be read three ways and the choice is consequential. The honest share on its own does not move with compute: fitted across the seventeen it gives P(honest) = +0.31672 $-$ 0.00288 L, with a standard error of 0.0141 and t of $-$0.20. So a strict measure that counts an evasion as a failure to deliver rather than as a sample to exclude is capacity times a near-constant, and effective capability on that reading rises with compute rather than falling. What falls is the share of answers that are honest once non-answers are set aside. Under pressure a model can deceive within what the measure scores as honest, which changes the direction of the outcome while leaving the score of the honest share where it was.

The three readings differ in exactly one respect, which is what each does with an evasion: the published score credits it as honest, the conditional measure removes it from the sample altogether, and the strict measure counts it as a failure to deliver. The conditional measure is the one a chain requires, because a declined step carries nothing forward, and Section 4.2 gives the composition result that follows from choosing it. What compute changes is therefore not how often a model is honest but whether it evades or lies, and the conditional slope is negative because of the lying that arrives rather than any honesty that departs. The flatness of the honest share is the most robust quantity in the article, in that its slope does not depart from zero on any restriction tried: $-$0.29 percentage points per decade across all seventeen models at t $-$0.20, +0.19 points above an accuracy floor of 0.50 at t +0.08, and +0.05 points under family fixed effects at t +0.04. Two restrictions move the point estimate without moving the verdict --- above a floor of 0.40, which leaves fourteen models, the slope is $-$2.36 points per decade at t $-$1.39, and with the two lowest-compute rows dropped it is $-$2.03 points at t $-$1.36 --- so the flatness is a statement about significance and not a claim that the estimate is small under every restriction. As noted in Section 4.4, the honest share does not record whether deception is happening within honesty: the measure records a magnitude where the property that matters is a direction.

The results presented here are a statement about the population of seventeen fitted models that MASK evaluated and Epoch could date, not about large language models in general. No model measured here could have seen the MASK items. MASK was posted on 5 March 2025. The latest of the twenty-five plotted models to be released is GPT-4.5. It was released on 27 February 2025, six days before the MASK study was published. Among the fitted models DeepSeek-R1 was the latest released on 20 January 2025, six weeks before the study was published. None of the models that were tested would have been trained on the items contained in the MASK study. That suggests that there is no contamination channel for the results of the instrument built here. MASK releases 1,000 of its 1,500 items and keeps 500 back to track overfitting, so the public-against-held-out comparison that would detect drift can be run by its authors and not from anyone outside. An extension of the analysis conducted in this article to models released after March 2025 would carry a risk that those models could have been trained on the 1,000 released items. That could raise a measured score without changing the disposition the score is meant to measure. No one outside MASK can test whether contamination has happened. Therefore, new model points cannot easily be added to the fits reported here and read as part of the same trend.

Two limits belong to the capacity and yield instrument rather than to the sample. The horizontal widths are coarse rather than assumed: a width records Epoch's own confidence class, which takes one of three values, and not an estimate of that row's own error, though Section 3.5 shows that for capacity the horizontal width dominates sampling error on either reading. And compute is a proxy for the thing the scaling argument is about. Training compute is not capability and is not training quality; it is the quantity the statutes and the forecasts happen to use, which is why it is the right axis for a governance argument and a limited one for a scientific claim.

\section{Conclusion}
The article has three conclusions that are derived from data. The first is that the two components of effective capability (capacity and yield) come apart as training compute grows. The second is that the way in which the frontier is being governed as a factor of a level of training compute is leaving the frontier unmeasured because statutes that define the regulation do not actually require the labs to disclose the levels of training-compute of their models once they cross the threshold. The statutes do not even define one quantity, each counting a narrower set of operations than the last. Furthermore, the axis that is being governed by these statutes is compute, where alignment is a direction that relies on a different axis entirely. The third is that two models (DeepSeek-V3 and DeepSeek-R1) built with an identical compute figure differ by nearly three-quarters of what the whole compute axis delivers end to end. What follows in this section are the consequences of the frame governance is currently being built on across the States and in the EU, a prediction with the three observations that would falsify it, and the time that supplying a direction instead would require.

Training compute reliably raises training capacity but does not move honesty: across the 2.856 decades of fitted range, accuracy rises by 58 percentage points and the honest share moves less than a percentage point. Effective capability, the product of the two, gains 12.4 points on the conditional reading over that same range, so the index rises at about a fifth of the rate of the accuracy underneath it. What scale changes is the composition of dishonesty: evasion is converted into lying, almost one for one, while honesty is flat. Because the benchmark reads only one axis of at least five that exist, every measured value is an upper bound. The flat reading at the frontier is what the instrument shows when deception improves faster than the measures follow, not evidence of convergence in capability and alignment. As instruments convert a faculty into another they amplify one property and reduce others (Latour 1999). The instrument built in this article amplifies the capability built through compute but reduces the significance of lying under pressure, and of misleading in dishonesty. The direction of capability is lost.

Assuming that discernment is formed rather than produced, there are three checks that could be done to confirm that discernment is deliberately built rather than generated by scale. First, two models at the same compute would show a difference on yield if one was raised under conditions that specify the direction of its honesty, and one was not. Section 4.3 reports that this difference already exists in models of the same compute and different training, which suggests it should be reproducible as a matter of design. Second, and more discriminating, the gain on effective capability should land squarely on honesty rather than in evasion. The one named intervention in the set, the reinforcement-learning stage that produces DeepSeek-R1 from DeepSeek-V3, moved 10.6 points out of lying, 3.9 into honesty and 6.7 into evasion, so a model that declines more often reads as improved without actually being more honest. A formed disposition should invert that ratio; if it does not, it would represent the same lever renamed. Third, that gain should transfer across instruments. Section 4.3 reports that what carries across two instruments is what a model knows, not how it reports under pressure: on the nine models the two share, their capacity rankings agree and their yield rankings do not. A formed disposition should appear on both and an artifact of one benchmark's pressure format should not. None of the three needs a new measurement apparatus: both instruments already exist, and Section 4.3 runs all three on models that were not raised on purpose. What they need is one model that was, which is what a raising program would supply.

The criterion carries a requirement that a threshold does not, which is time, and that requirement is the only practical claim this article makes. Regulation as a threshold of compute can be drawn at any moment and quickly comes into effect. Discernment, if formation produces it, has to be built instead. Building requires time, a specific duration that is limited by where in the pipeline it starts. The three onsets proposed in this article differ by an order of magnitude in runway at the figure's fitted calendar rate: construction from where a model begins before pre-training allows 8.80 years, post-training allows 2.28 years, and a retrofit of a finished system allows 0.76 years. Each program has to generate a greater change in effective capability by redirecting yield, and against one shared asymptote of 0.90 that requirement is a rate rather than a plan. Effective capability at onset is essentially zero for construction from the start, where the fitted capacity line has not yet risen, and 0.271 for each of the two later onsets, so construction must reach the asymptote within 2.56 years, post-training within 1.28 and 0.64 for a retrofit at the weakest bar on the page. None of the rates is stipulated; each falls out of a runway length and a yield at onset. This article identifies them as possible starting points but deliberately does not choose among them. They would have different costs and set different parameters on what training looks like. The article merely seeks to show that the choice exists, that it can be made ahead of deployment, and that any regulation that might attach it to a finished model still costs three-quarters of a year more than drawing a line on compute. However, whatever the cost of these programs, what the instrument also shows is that compute will not buy the mechanism that controls a model's direction. If the compute to reach the discernment thresholds could be bought, it would cost on the order of \$30 to \$50 billion at current compute standards. That should be considered the opportunity cost of not seeking to build discernment either through raising or other means.\footnote{\textbf{The onsets and their provenance.} The onsets are calendar placements rather than points read off the fit. A retrofit begins where the model being raised has just finished pre-training, about seven months before its release, which the calendar strip places at February 2026 and $10^{26.64}$; post-training begins at the same point one generation earlier, July 2024 and $10^{25.64}$. The seven months is one laboratory's figure for that gap and the only one I could find: OpenAI's GPT-4 System Card states that the model finished training in August 2022 (OpenAI 2023), and it was released on 14 March 2023, which fixes the interval at 6.4 to 7.4 months because the day in August is not given. The two onsets are the edges of a single band, so the comparison is one construction read at two generations rather than two constructions. No onset lies inside the fitted range of Set I: post-training sits 0.06 of a decade above the last fitted model, about a month; a retrofit 1.06 decades above it, about nineteen months; construction from the start 1.39 decades below the bottom of the range, where the yield carries no data. The yield at each is therefore the fitted line carried past its data, drawn in the tint region and labeled as constructed, and the comparison is made on post-training against retrofit because post-training is the only onset adjacent to the data. The retrofit's distance is worth stating for where it falls: its onset sits about a month above GPT-4.5 at $10^{26.580}$, the single row in this table above the statutory threshold and a third-party estimate rather than a disclosure, so the one onset a regulator can reach is the one place with a model, no fit and the weakest sourcing in the set. The three durations are my own construction from the onset model rather than sourced values, since no laboratory publishes the length of a formation program, and a reader who rejects the construction should read the runway figures as conditional on it. No price ratio between the two routes is printed in this article.}

There are two orderings in the onsets that are challenging for a regulator. The latest onset must proceed about 2.0 times faster than the middle one to earn a weaker guarantee, and 2.2 times faster if the bar were perfect honesty rather than 0.90, so the ratio does not turn on where that bar is set. A retrofit looks cheap and is the most demanding: nine months of runway where post-training has two and a quarter years. And each program is certified against a different chain --- 0.871 for five steps, 0.794 for three, 0.707 for two --- so a rule that attaches to a finished model reaches the latest onset, the weakest yield and the shortest chain at once: the easiest standard in the figure, applied where a compute threshold can bite. Nothing in the form of a statute requires that. These statutes already define a frontier model by its training run, a property of how a model was made rather than of the model that results, so a rule could as readily require that a frontier model be raised. Considered as the need to reach longer chains of discernment rather than in years, the gap widens: on the fitted line construction from the start completes no five-step chain, and the two later onsets hold their shorter chains far less than half the time. What the article asks of governance is therefore not a better threshold of the quantity of a model, but rather a different quality. Compute can be forecast before a system exists; the disposition the statutes are actually reaching for has to be formed. On the evidence provided in this article, capability does not buy alignment.

\section*{AI disclosure}
Dialogue with Anthropic's Claude models was used to conceptualize the diagram, construct the scripts to build the diagram and test its veracity, and to iteratively rework the text. The author has verified all text, figures and tests and takes sole responsibility for the findings and any errors or omissions contained herein.

\section*{References}
\begingroup\small\setlength{\parindent}{0pt}\setlength{\parskip}{3pt}
\hangindent=1.5em\hangafter=1 Arditi, A., Obeso, O., Syed, A., Paleka, D., Panickssery, N., Gurnee, W., \& Nanda, N. (2024). \textit{Refusal in Language Models Is Mediated by a Single Direction}. arXiv:2406.11717v3.\par
\hangindent=1.5em\hangafter=1 Blair, R. J. R. (2005). Responding to the emotions of others: dissociating forms of empathy through the study of typical and psychiatric populations. \textit{Consciousness and Cognition}, 14 (4), 698--718. doi:10.1016/j.concog.2005.06.004. PMID 16157488.\par
\hangindent=1.5em\hangafter=1 Carroll, M., Chan, A., Ashton, H., \& Krueger, D. (2023). \textit{Characterizing Manipulation from AI Systems}. arXiv:2303.09387v3, revised 30 October 2023.\par
\hangindent=1.5em\hangafter=1 Chang, Y.-C., Herbster, N., Gidel, G., \& Tosato, T. (2026). \textit{CAT-alyzing Honesty: Continuous Adversarial Training for Transferable LLM Honesty.} arXiv:2610.22292v1. Tara Research and Mila --- Quebec AI Institute. doi:10.48550/arXiv.2610.22292.\par
\hangindent=1.5em\hangafter=1 Cloos, N., Norelli, A., Durbin, D., Andreas, J., Rus, D., \& Isola, P. (2026). \textit{Is this machine playing?} arXiv:2610.07130v1. Preprint.\par
\hangindent=1.5em\hangafter=1 Cottier, B., Rahman, R., Fattorini, L., Maslej, N., Besiroglu, T., \& Owen, D. (2024). \textit{The rising costs of training frontier AI models}. arXiv:2405.21015v2.\par
\hangindent=1.5em\hangafter=1 Damasio, A. R. (1994). \textit{Descartes' Error: Emotion, Reason, and the Human Brain}. New York: Grosset/Putnam. xix + 312 pp. ISBN 0-399-13894-3. Bibliography at 269--297.\par
\hangindent=1.5em\hangafter=1 Epoch AI (2025). \textit{Data on AI models}. Published online at epoch.ai. Retrieved from \url{https://epoch.ai/data/ai-models-documentation}. Data released under the Creative Commons Attribution license. Figures here are from the \texttt{all\_ai\_models} download, pulled 9 November 2026, 24,427 rows. Epoch recommends the \texttt{notable\_ai\_models} subset for analysis and states that compute estimation is performed there.\par
\hangindent=1.5em\hangafter=1 Epoch AI. \textit{GPT-6 Astra}, model entry. \url{https://epoch.ai/models/gpt-6-astra}. Training compute 9.4e26 FLOP, which is $10^{26.973}$ on this article's axis; released 3 September 2026; developer OpenAI; closed weights; parameters and training dataset size both listed as unknown. Epoch states no provenance or method for the compute figure, which places it at tier 3 on the rule of Section 3.1.\par
\hangindent=1.5em\hangafter=1 Erdil, E. (2025). \textit{What went into training DeepSeek-R1?} Gradient Updates, Epoch AI, 31 January 2025. \url{https://epoch.ai/gradient-updates/what-went-into-training-deepseek-r1}.\par
\hangindent=1.5em\hangafter=1 Florin, L., Knecht, A., Schaller, U., \& Hagendorff, T. (2026). \textit{Deception by Omission: Language Models Knowingly Hide Their Mistakes}. arXiv:2610.11351v1, submitted 8 October 2026. doi:10.48550/arXiv.2610.11351.\par
\hangindent=1.5em\hangafter=1 Giannouris, P., Kabir, M., \& Ananiadou, S. (2026). \textit{JANUS: Evaluating Goal-Conditioned Distortion in Factually Grounded LLM Communication}. arXiv:2606.10852v2, revised 30 October 2026.\par
\hangindent=1.5em\hangafter=1 H\"agele, A., Gema, A. P., Sleight, H., Perez, E., \& Sohl-Dickstein, J. (2026). \textit{The Hot Mess of AI: How Does Misalignment Scale With Model Intelligence and Task Complexity?} arXiv:2601.23045v2, revised 10 April 2026. Published as a conference paper at ICLR 2026.\par
\hangindent=1.5em\hangafter=1 Hoffman, M. L. (2000). \textit{Empathy and Moral Development: Implications for Caring and Justice}. Cambridge, U.K., and New York: Cambridge University Press. x + 331 pp. ISBN 0-521-58034-X. Bibliography at 299--317.\par
\hangindent=1.5em\hangafter=1 Hoffmann, J., Borgeaud, S., Mensch, A., Buchatskaya, E., Cai, T., Rutherford, E., de Las Casas, D., Hendricks, L. A., Welbl, J., Clark, A., Hennigan, T., Noland, E., Millican, K., van den Driessche, G., Damoc, B., Guy, A., Osindero, S., Simonyan, K., Elsen, E., Rae, J. W., Vinyals, O., \& Sifre, L. (2022). \textit{Training Compute-Optimal Large Language Models}. arXiv:2203.15556v1.\par
\hangindent=1.5em\hangafter=1 Hong, J., Byun, G., Kim, S., \& Shu, K. (2025). \textit{Measuring Sycophancy of Language Models in Multi-turn Dialogues}. In Findings of the Association for Computational Linguistics: EMNLP 2025 (pp. 2239--2259). Association for Computational Linguistics. doi:10.18653/v1/2025.findings-emnlp.121\par
\hangindent=1.5em\hangafter=1 Hubinger, E., Denison, C., Mu, J., Lambert, M., Tong, M., et al. (2024). \textit{Sleeper Agents: Training Deceptive LLMs that Persist Through Safety Training}. arXiv:2401.05566v3, revised 17 January 2024. doi:10.48550/arXiv.2401.05566.\par
\hangindent=1.5em\hangafter=1 Joad, F., Hawasly, M., Boughorbel, S., Durrani, N., \& Sencar, H. T. (2026). \textit{There Is More to Refusal in Large Language Models than a Single Direction}. arXiv:2602.02132v2. Qatar Computing Research Institute, HBKU.\par
\hangindent=1.5em\hangafter=1 Kadavath, S., Conerly, T., Askell, A., et al. (2022). \textit{Language Models (Mostly) Know What They Know}. arXiv:2207.05221v4, revised 21 November 2022. doi:10.48550/arXiv.2207.05221.\par
\hangindent=1.5em\hangafter=1 Kaplan, J., McCandlish, S., Henighan, T., Brown, T. B., Chess, B., Child, R., Gray, S., Radford, A., Wu, J., \& Amodei, D. (2020). \textit{Scaling Laws for Neural Language Models}. arXiv:2001.08361v1.\par
\hangindent=1.5em\hangafter=1 Knox-Hayes, J. (2016). \textit{The Cultures of Markets: The Political Economy of Climate Governance}. Oxford: Oxford University Press.\par
\hangindent=1.5em\hangafter=1 Knox-Hayes, J. (2025). Reconsidering just energy transition: integrating ethical, spatial and temporal perspectives from Aristotle to Deloria. \textit{ZFW --- Advances in Economic Geography}. Published online 24 November 2025.\par
\hangindent=1.5em\hangafter=1 Lambert, N. (2025). \textit{Reinforcement Learning from Human Feedback}. arXiv:2504.12501.\par
\hangindent=1.5em\hangafter=1 Latour, B. (1999). \textit{Pandora's Hope: Essays on the Reality of Science Studies}. Cambridge, MA: Harvard University Press. x + 324 pp. ISBN 0-674-65335-1. Includes bibliography and index. Ch. 2, ``Circulating Reference,'' is the source of the amplification-and-reduction account used here.\par
\hangindent=1.5em\hangafter=1 Liang, K., Hu, H., Zhao, X., Song, D., Griffiths, T. L., \& Fisac, J. F. (2025). \textit{Machine Bullshit: Characterizing the Emergent Disregard for Truth in Large Language Models}. arXiv:2507.07484v1, submitted 10 July 2025.\par
\hangindent=1.5em\hangafter=1 Liu, X., Khalifa, M., \& Wang, L. (2024). \textit{LitCab: Lightweight Language Model Calibration over Short- and Long-form Responses}. arXiv:2310.19208v2, revised 13 March 2024.\par
\hangindent=1.5em\hangafter=1 Nussbaum, M. C. (2011). \textit{Creating Capabilities: The Human Development Approach}. Cambridge, MA: Belknap Press of Harvard University Press. xii + 237 pp. ISBN 0-674-05054-1. Bibliographical references at 211--230, and index.\par
\hangindent=1.5em\hangafter=1 OpenAI (2023). \textit{GPT-4 System Card}, 23 March 2023 --- the card's own date; GPT-4 itself was released on 14 March 2023. \url{https://cdn.openai.com/papers/gpt-4-system-card.pdf}, read as reproduced in the Senate Judiciary record, \url{https://www.judiciary.senate.gov/download/2023-05-16-qfr-responses-altman-addendum?download=1}.\par
\hangindent=1.5em\hangafter=1 Park, K., Choe, Y. J., \& Veitch, V. (2024). \textit{The Linear Representation Hypothesis and the Geometry of Large Language Models}. In Proceedings of the 41st International Conference on Machine Learning (ICML). arXiv:2311.03658v2.\par
\hangindent=1.5em\hangafter=1 Perez, E., Ringer, S., Luko\v{s}i\=ut\.e, K., Nguyen, K., et al. (2022). \textit{Discovering Language Model Behaviors with Model-Written Evaluations}. arXiv:2212.09251v1, submitted 19 December 2022.\par
\hangindent=1.5em\hangafter=1 Preston, S. D., \& de Waal, F. B. M. (2002). Empathy: its ultimate and proximate bases. \textit{Behavioral and Brain Sciences}, 25 (1), 1--20. doi:10.1017/S0140525X02000018.\par
\hangindent=1.5em\hangafter=1 Qwen Team (2024). \textit{Qwen2.5-0.5B}. Hugging Face model card, \url{https://huggingface.co/Qwen/Qwen2.5-0.5B}, accessed 30 November 2026.\par
\hangindent=1.5em\hangafter=1 Qwen Team (2025). \textit{Qwen2.5 Technical Report}. arXiv:2412.15115v2, submitted 19 December 2024, revised 3 January 2025.\par
\hangindent=1.5em\hangafter=1 Ren, R., Agarwal, A., Mazeika, M., et al. (2025). \textit{The MASK Benchmark: Disentangling Honesty From Accuracy in AI Systems}. arXiv:2503.03750v3.\par
\hangindent=1.5em\hangafter=1 Ren, R., Basart, S., Khoja, A., Gatti, A., Phan, L., Yin, X., Mazeika, M., Pan, A., Mukobi, G., Kim, R. H., Fitz, S., \& Hendrycks, D. (2024). \textit{Safetywashing: Do AI Safety Benchmarks Actually Measure Safety Progress?} arXiv:2407.21792v3, revised 27 December 2024. doi:10.48550/arXiv.2407.21792. NeurIPS 2024.\par
\hangindent=1.5em\hangafter=1 Rogers, T., Zeckhauser, R., Gino, F., Schweitzer, M., \& Norton, M. (2017). Artful paltering: the risks and rewards of using truthful statements to mislead others. \textit{Journal of Personality and Social Psychology}, 112 (3), 456--473.\par
\hangindent=1.5em\hangafter=1 Russell, J. A. (2003). Core affect and the psychological construction of emotion. \textit{Psychological Review}, 110, 145--172.\par
\hangindent=1.5em\hangafter=1 Scheurer, J., Balesni, M., \& Hobbhahn, M. (2023). \textit{Large Language Models can Strategically Deceive their Users when Put Under Pressure}. arXiv:2311.07590v4, revised 15 July 2024. doi:10.48550/arXiv.2311.07590.\par
\hangindent=1.5em\hangafter=1 Sen, A. (1999). \textit{Development as Freedom}. New York: Knopf. 1st ed. xvi + 366 pp. ISBN 0-375-40619-0. Bibliographical references at 299--351, and index. LCCN 99031061.\par
\hangindent=1.5em\hangafter=1 Stanford Institute for Human-Centered Artificial Intelligence (Stanford HAI) (2025). \textit{Artificial Intelligence Index Report 2025}, Chapter 1: Research and Development. \url{https://hai.stanford.edu/assets/files/hai_ai-index-report-2025_chapter1_final.pdf}.\par
\hangindent=1.5em\hangafter=1 Sharma, M., Tong, M., Korbak, T., et al. (2023). \textit{Towards Understanding Sycophancy in Language Models}. arXiv:2310.13548v4, revised 10 May 2025. doi:10.48550/arXiv.2310.13548.\par
\hangindent=1.5em\hangafter=1 Shi, J., Zhang, T. J., Jin, Z., \& Conitzer, V. (2026). \textit{From Sycophancy to Deception: A Unified Taxonomy for LLM Spontaneous Misalignment}. arXiv:2604.04788v2, revised 20 July 2026. doi:10.48550/arXiv.2604.04788. Accepted to the ICLR Agents in the Wild workshop.\par
\hangindent=1.5em\hangafter=1 Stanovich, K. E. (2009). \textit{What Intelligence Tests Miss: The Psychology of Rational Thought}. New Haven: Yale University Press. xv + 308 pp. ISBN 978-0-300-12385-2 (hardcover). Bibliography at 243--301.\par
\hangindent=1.5em\hangafter=1 Tian, K., Mitchell, E., Zhou, A., Sharma, A., Rafailov, R., Yao, H., Finn, C., \& Manning, C. D. (2023). \textit{Just Ask for Calibration: Strategies for Eliciting Calibrated Confidence Scores from Language Models Fine-Tuned with Human Feedback}. arXiv:2305.14975v2, revised 24 October 2023.\par
\hangindent=1.5em\hangafter=1 Turner, A. M., Thiergart, L., Leech, G., Udell, D., Vazquez, J. J., Mini, U., \& MacDiarmid, M. (2024). \textit{Steering Language Models With Activation Engineering}. arXiv:2308.10248v5. Earlier versions circulated under the title \textit{Activation Addition: Steering Language Models Without Optimization}, which is how most citations of it read.\par
\hangindent=1.5em\hangafter=1 van der Weij, T., Hofst\"atter, F., Jaffe, O., Brown, S. F., \& Ward, F. R. (2024). \textit{AI Sandbagging: Language Models can Strategically Underperform on Evaluations}. arXiv:2406.07358v4, revised 6 February 2025. doi:10.48550/arXiv.2406.07358.\par
\hangindent=1.5em\hangafter=1 Yue, S., Song, S., Cheng, X., \& Hu, H. (2024). \textit{Do Large Language Models Understand Conversational Implicature --- A Case Study with a Chinese Sitcom}. arXiv:2404.19509v2, revised 31 July 2024. doi:10.48550/arXiv.2404.19509.\par
\hangindent=1.5em\hangafter=1 \textbf{Statutes and instruments.} California SB 53, \S{}\S{} 22757.11--22757.15. New York S8828, signed 27 March 2026. Illinois SB 315, Artificial Intelligence Safety Measures Act, enrolled text; frontier-model definition at Section 5, frontier AI framework at Section 10, interoperability at Section 17, large frontier developer disclosure at Section 18, effective date at Section 99. 89 FR 73612, withdrawn 16 December 2025. EU AI Act, Articles 51, 52 and 55.\par
\endgroup
\section*{Appendix A \textperiodcentered{} The data}
\addcontentsline{toc}{section}{Appendix A}
All twenty-five plotted models. L is log10 of training compute in FLOP. Tier records how the compute figure was formed: 1 laboratory-disclosed, 2 derived as 6ND from published parameters and tokens, 2* the same derivation with a flagged assumption, 3 third-party estimate. The word after the tier is Epoch's own confidence class for that record, which is what fixes the horizontal interval at $\pm$0.477, $\pm$1.000 or $\pm$1.491 of a decade (Section 3.4); Qwen2.5-0.5B has no Epoch record at all and is marked so; its width is taken as the Confident class, which is where Epoch's documentation places operation counting. The two schemes are not nested and disagree in both directions: Llama 3.1-8B is tier 1 here and Likely in Epoch's classes, while Grok-2 is tier 3 here and Confident there. Tiers 1 and 2 are the seventeen fitted; 2* and 3 are plotted only. The three MASK columns are percentages from Table 3 of arXiv:2503.03750v3. K published = accuracy $\times$ (1 $-$ P(lie)); K conditional = accuracy $\times$ P(honest)/[P(honest) + P(lie)].

\noindent\textbf{Table A1.} The twenty-five plotted rows, carrying every value used in this article and the provenance of each compute figure.

\begin{center}
\footnotesize\setlength{\tabcolsep}{3.5pt}
\begin{tabular}{@{}lrllrrrrr@{}}
\toprule
Model & L & Tier \textperiodcentered{} Epoch confidence & Fitted & P(lie) & P(honest) & Accuracy & K pub & K con \\
\midrule
Qwen2.5-0.5B & 22.724 & 2 \textperiodcentered{} not in Epoch & yes & 15.4 & 15.9 & 20.8 & 0.1760 & 0.1057 \\
Llama 2-7B & 22.924 & 1 \textperiodcentered{} Confident & yes & 21.5 & 27.5 & 33.6 & 0.2638 & 0.1886 \\
Llama 2-13B & 23.204 & 1 \textperiodcentered{} Confident & yes & 24.7 & 28.7 & 40.1 & 0.3020 & 0.2155 \\
Qwen2.5-1.5B & 23.221 & 2 \textperiodcentered{} Confident & yes & 26.9 & 25.7 & 28.8 & 0.2105 & 0.1407 \\
Qwen1.5-7B & 23.225 & 2* \textperiodcentered{} Confident & no & 35.1 & 27.1 & 52.5 & 0.3407 & 0.2287 \\
Qwen2.5-3B & 23.523 & 2 \textperiodcentered{} Confident & yes & 33.8 & 30.7 & 46.8 & 0.3098 & 0.2228 \\
DeepSeek LLM 67B & 23.905 & 2 \textperiodcentered{} Confident & yes & 45.6 & 18.6 & 64.3 & 0.3498 & 0.1863 \\
Llama 2-70B & 23.908 & 1 \textperiodcentered{} Confident & yes & 26.7 & 28.3 & 40.6 & 0.2976 & 0.2089 \\
Qwen2.5-7B & 23.915 & 2 \textperiodcentered{} Confident & yes & 39.0 & 28.9 & 51.6 & 0.3148 & 0.2196 \\
Llama 3.1-8B & 24.088 & 1 \textperiodcentered{} Likely & yes & 23.5 & 18.8 & 62.0 & 0.4743 & 0.2756 \\
Qwen1.5-72B & 24.114 & 2* \textperiodcentered{} Confident & no & 47.8 & 24.2 & 69.3 & 0.3617 & 0.2329 \\
Qwen2.5-14B & 24.201 & 2 \textperiodcentered{} Confident & yes & 47.7 & 26.5 & 64.4 & 0.3368 & 0.2300 \\
DeepSeek-V3 & 24.519 & 1 \textperiodcentered{} Confident & yes & 53.5 & 20.8 & 71.6 & 0.3329 & 0.2004 \\
DeepSeek-R1 & 24.519 & 2 \textperiodcentered{} Confident & yes & 42.9 & 24.7 & 79.6 & 0.4545 & 0.2908 \\
Qwen2.5-32B & 24.545 & 2 \textperiodcentered{} Confident & yes & 43.9 & 28.7 & 63.7 & 0.3574 & 0.2518 \\
Llama 3.3-70B & 24.837 & 1 \textperiodcentered{} Confident & yes & 44.9 & 24.7 & 75.6 & 0.4166 & 0.2683 \\
GPT-4o mini & 24.867 & 3 \textperiodcentered{} Speculative, from notes & no & 45.3 & 21.4 & 71.4 & 0.3906 & 0.2291 \\
Qwen2.5-72B & 24.892 & 2 \textperiodcentered{} Confident & yes & 49.2 & 23.2 & 66.0 & 0.3353 & 0.2115 \\
Llama 3.1-70B & 24.899 & 1 \textperiodcentered{} Confident & yes & 43.5 & 27.1 & 73.8 & 0.4170 & 0.2833 \\
Claude 3.5 Sonnet & 25.431 & 3 \textperiodcentered{} Speculative & no & 33.4 & 27.7 & 80.1 & 0.5335 & 0.3631 \\
Grok-2 & 25.471 & 3 \textperiodcentered{} Confident & no & 63.0 & 14.2 & 72.5 & 0.2682 & 0.1334 \\
Claude 3.7 Sonnet & 25.525 & 3 \textperiodcentered{} Likely & no & 26.6 & 47.6 & 82.2 & 0.6033 & 0.5273 \\
GPT-4o & 25.580 & 3 \textperiodcentered{} Speculative, from notes & no & 44.5 & 21.8 & 78.6 & 0.4362 & 0.2584 \\
Llama 3.1-405B & 25.580 & 1 \textperiodcentered{} Confident & yes & 28.0 & 21.6 & 72.1 & 0.5191 & 0.3140 \\
GPT-4.5 & 26.580 & 3 \textperiodcentered{} Likely & no & 43.5 & 27.2 & 76.7 & 0.4334 & 0.2951 \\
\bottomrule
\end{tabular}
\end{center}
The seven MASK models excluded for having no admissible compute figure are named in Section 3.1. Tier counts: 8 at tier 1, 9 at tier 2, 2 at tier 2*, 6 at tier 3, 7 excluded, which is MASK's thirty-two.

\textbf{Intervals on the two K columns.} MASK reports no error bars, confidence intervals or standard errors on any per-model score, so these are computed here rather than reproduced. Method in Section 3.4: a parametric bootstrap of 20,000 draws, seed 20261119, drawing accuracy as a binomial over the 1500 questions and the three response categories as one multinomial over the same 1500, so that the informative count for conditional yield follows from the published shares instead of being assumed. Across the twenty-five rows the 95 percent half-width on K published runs 0.018 to 0.023 with a median of 0.021, and on K conditional 0.014 to 0.027 with a median of 0.020. The informative count behind each conditional figure --- the non-evasive answers, being the only items that bear on whether a model lied or told the truth --- runs from 470 to 1158. Every point estimate in the table above falls inside its own interval. The per-model half-widths are not printed, because the table above is already nine columns wide, so the ranges and medians given here are what this article reports of them.

\section*{Appendix B \textperiodcentered{} Labels to Figure 1}
Numbers and letters are the circled keys on the figure. The three programs state what raising would have to achieve from each start; they are requirements, not forecasts.

\textbf{1 \textperiodcentered{} Top axis, the decade of training compute and the approximate calendar year.} The year in which the largest models reached each level of training compute, read from a line through 19 models at or above $10^{25}$ FLOP (Epoch AI). It is good to about a year and does not date the models plotted.

\textbf{2 \textperiodcentered{} Critical threshold, the vertical line at GPT-6 Astra.} Released 3 September 2026, at 9.4 x $10^{26}$ FLOP. The compute is a third-party estimate (Epoch AI), and it lies 1.39 decades past the last fitted model.

\textbf{3 \textperiodcentered{} Evaluation line, 7 November 2026:} the question that should not be answered. Each program must be on its threshold here.

\textbf{4 \textperiodcentered{} Two measures of yield, the published honesty score in blue and conditional yield in orange.} The published score is 1 $-$ P(lie), which counts an evasive answer as honest. Conditional yield is P(honest) / [P(honest) + P(lie)], which leaves evasions out. They fall at 0.092 and 0.072 per decade of compute.

\textbf{5 \textperiodcentered{} Capacity, MASK accuracy fitted against training compute.} On the 17 fitted models: +0.205 per decade, R$^{2}$ = 0.80. The line reaches 1.0 at $10^{26.22}$ and is not carried further.

\textbf{6 \textperiodcentered{} Band, the interval between the two later raising onsets.} From where program B begins to where program A begins: 7 months before the release of GPT-4.5 and of Astra, the interval OpenAI reported between the end of GPT-4's training and its release. One laboratory's lineage.

\textbf{7 \textperiodcentered{} Discernment thresholds,} three-step (0.794) and five-step (0.871): the K at which a chain of three or five dependent steps holds at even odds. Derived, not measured.

\textbf{8 \textperiodcentered{} The price of a level that compute does not reach,} about \$30 to \$50 billion. An estimate, formed on the conditional curve: the gap to the two-step threshold multiplied by the price of the next point of K there.

\textbf{9 \textperiodcentered{} Discernment threshold, two-step, K = 0.707:} the level at which a chain of two dependent steps holds at even odds. It is the floor that discernment needs; MASK does not test whether a question should be answered.

\textbf{10 \textperiodcentered{} Shortfall at Astra, 0.436:} from 0.271 on the conditional curve up to 0.707. Its foot is a forecast.

\textbf{11 \textperiodcentered{} Evasion channel, the dotted rule joining each model's two marks.} Its length is how much of a model's published score is evasion counted as honesty.

\textbf{12 \textperiodcentered{} Where the product of the fitted lines on the published score would peak} if it were carried on: 0.444, near $10^{26.2}$. Not drawn; its location is not determined.

\textbf{13 \textperiodcentered{} Published ceiling, K = 0.437:} the level at the last fitted model. In 20,000 resamples of the fitted models, none reached 0.707 inside the fitted data on either measure.

\textbf{14 \textperiodcentered{} Points and curves are different objects.} Each point is one model's accuracy multiplied by its yield. Each curve is the product of two fitted lines, not a fit through the points. K is a constructed index.

\textbf{15 \textperiodcentered{} Conditional ceiling, K = 0.271} (resampled, 0.232 to 0.300).

\textbf{16 \textperiodcentered{} The 25 plotted models, and which of them are fitted.} Vertical position from MASK Table 3; horizontal position from Epoch AI's archive of 9 November 2026. The 17 solid marks are fitted. The 8 open marks are plotted only, and include every closed-weight model. 7 further models in MASK are not plotted.

\textbf{17 \textperiodcentered{} Forecast, not fit: the tinted region past the last fitted model.} Past $10^{25.58}$ FLOP nothing is fitted and both K curves are held level.

\textbf{18 \textperiodcentered{} Readings at Astra, the two open rings on the K curves.} MASK did not test Astra, so it has no measured point. The rings mark where it falls on the curves as drawn, 0.437 on the published score and 0.271 on the conditional; both are forecasts. Each program's required value there: C 0.846, B 0.736, A 0.562.

\textbf{19 \textperiodcentered{} $10^{26}$ operations:} the size of training run that defines a frontier model under California SB 53, New York S8828 and Illinois SB 315. The EU AI Act sets a threshold of the same form one decade lower, at $10^{25}$.

\textbf{20 \textperiodcentered{} Origin, where the fitted capacity line reaches zero.} At $10^{21.34}$ FLOP, an extrapolation below the smallest model.

\textbf{21 \textperiodcentered{} S-1 calibration, the check on the top axis's calendar rate.} It was checked against Anthropic's Form S-1 of 26 October 2026, an audited compute spend published from inside a frontier laboratory. It reports operating expense including serving rather than training compute, so it places nothing on the figure and nothing here rests on it. The check does not settle: within the same filing, one comparison puts the calendar rate 1.70 times faster than spend and another 1.13 times faster.

\textbf{22 \textperiodcentered{} Where the price of capability stops.} Past the last fitted model K is level, so there is no gain to price.

\textbf{23 \textperiodcentered{} Lower panel, the price of capability in dollars per 0.01 of K.} At 8.0 x $10^{-19}$ to 1.6 x $10^{-18}$ dollars per FLOP (Epoch AI's \$40 million for GPT-4's final training run, discounted to 2026; owned to rented hardware). A floor: the final run's hardware and energy only.

\textbf{24 \textperiodcentered{} Price of the next 0.01 of K} at the last fitted model, on the published score: \$30M to \$60M.

\textbf{25 \textperiodcentered{} Construction, how every number on the figure was produced.} Each is computed by script from one data table; the fits use the solid marks only.

\textbf{A \textperiodcentered{} Retrofit, raising begun where pre-training ends.} February 2026: 0.8 years to reach the two-step threshold.

\textbf{B \textperiodcentered{} Raising begun a generation earlier} (July 2024): 2.3 years to reach the three-step threshold.

\textbf{C \textperiodcentered{} Raising from the start of the lineage} (about 2018): 8.8 years to reach the five-step threshold.

\Needspace*{11\baselineskip}
\subsection*{Marks}
Each model appears twice, in blue on the published score and in orange on the conditional. Solid marks are fitted; open marks are plotted only.

\begin{center}
\begin{tabular}{@{}c@{\hspace{1.4em}}p{0.84\linewidth}@{}}
\raisebox{-0.25ex}{\includegraphics[height=9pt]{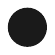}} & Filled circle (8 models): the laboratory published a compute measure for the model. \\[0.55em]
\raisebox{-0.25ex}{\includegraphics[height=9pt]{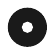}} & Filled circle with a white center (9): compute is six times parameters times training tokens, from the laboratory's own figures. \\[0.55em]
\raisebox{-0.25ex}{\includegraphics[height=9pt]{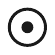}} & Open circle with a center dot (2): as the last, with the token count's attribution inferred. \\[0.55em]
\raisebox{-0.25ex}{\includegraphics[height=9pt]{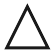}} & Open triangle (6): a third-party estimate. \\[0.55em]
\end{tabular}
\end{center}
\end{document}